\documentclass[a4paper,10pt]{article}
\pdfoutput=1
\usepackage{jheppub}
\usepackage{amsmath}
\usepackage{amssymb,mathtools}
\usepackage{color}
\usepackage{graphicx}
\usepackage{hyperref}
\usepackage{xspace,slashed}
\usepackage[utf8]{inputenc}
\usepackage{multirow}
\usepackage{algorithm}
\usepackage{algorithmic}
\usepackage{stackengine}
\usepackage{enumitem}
\usepackage{etoolbox}
\usepackage{multirow}
\usepackage{array}
\usepackage{physics}

\usepackage{cleveref}

\usepackage{mathrsfs}

\newtoggle{draft}

\togglefalse{draft}

\iftoggle{draft} {
  \usepackage{changes}
}{%
  \usepackage[final]{changes}
}

\definechangesauthor[name=pn, color=blue]{pn}
\definechangesauthor[name=km, color=magenta]{km}

\usepackage{booktabs}

\makeatletter
\g@addto@macro\bfseries{\boldmath}
\makeatother

\newcommand{\iden}{I}

\newcommand{\rmd}{\mathrm{d}}

\newcommand{\eps}{\epsilon}
\newcommand{\ep}{\epsilon}

\newcommand{\Tau}{{\cal T}_0}
\newcommand{\TauBar}{{\cal T}^{\rm inc.}_0}
\newcommand{\TauHat}{\hat{\cal T}_0}
\newcommand{\TauN}{{\cal T}_N}

\iftoggle{draft} {
  \newcommand{\tobedeleted}[1]{\textcolor{azure}{#1}}
  
}{%
  \newcommand{\tobedeleted}[1]{}
  
}

\newcommand{\be}{\begin{equation}}
\newcommand{\ee}{\end{equation}}

\newcommand{\LT}{\mathscr{L}}
\newcommand{\cL}{\mathcal{L}}

\usepackage{soul}
\allowdisplaybreaks

\definecolor{azure}{rgb}{0.0, 0.9, 1.0}
\definecolor{aifixcolor}{RGB}{255,0,0}

\newcommand{\TTPaff}{Institute for Theoretical Particle Physics,
  KIT, 76128 Karlsruhe, Germany}
\newcommand{\CERNaff}{CERN, Theoretical Physics Department, CH-1211 Geneva 23,
Switzerland}
\newcommand{\EDBaff}{Higgs Centre for Theoretical Physics,
School of Physics and Astronomy,
The University of Edinburgh, Edinburgh EH9 3FD, Scotland, UK}

\preprint{
  \begin {flushright}
    TTP26-046, P3H-26-101, CERN-TH-2026-222
  \end{flushright}
}

\title{N$^3$LO $0$-Jettiness soft function with NLO subtractions}
\author[a]{Luca Buonocore,}
\author[a]{Maximilian Delto,}
\author[b]{Kirill Melnikov,}
\author[a]{Pier Francesco Monni,}
\author[c]{Andrey Pikelner,}
\author[a]{and Gherardo Vita}

\affiliation[b]{\TTPaff}
\affiliation[a]{\CERNaff}
\affiliation[c]{\EDBaff}

\abstract{
We present a semi-numerical calculation of the three-loop QCD soft function for $0$-Jettiness using the approach introduced in Ref.~\cite{Buonocore:2026yai}. For maximally non-Abelian contributions, the method employs an inclusive variant of the observable whose soft function can be computed analytically, while the finite difference between the exact and inclusive soft functions is evaluated numerically. This construction effectively reduces the infrared structure of the N$^3$LO calculation to that of an NLO problem, enabling the use of simple subtraction methods. As a proof of concept, we compute the maximally non-Abelian contributions to the three-loop $0$-Jettiness soft function, with the remaining terms fixed by exponentiation of lower-order corrections. Our result provides an independent validation of the $0$-Jettiness N$^3$LO QCD soft function calculated in Ref.~\cite{Baranowski:2024vxg} and demonstrates the potential of this approach for computing the dipole part of the N$^3$LO $N$-Jettiness soft functions in processes with multiple hard legs. We also provide an explicit formulation of the method for any $N$.}

\begin{document}
\maketitle

\section{Introduction}
The recent determination of the three-loop soft function for the $0$-Jettiness observable in Ref.~\cite{Baranowski:2024vxg} represents an important development in the computation of higher-order matrix elements of soft operators in soft-collinear effective theory (SCET). Due to its complexity, this calculation relies on advanced techniques for the evaluation of multiloop Feynman integrals, together with dedicated methods for treating the phase-space constraints imposed by the measurement function~\cite{Baranowski:2021gxe,Baranowski:2020xlp,Baranowski:2022khd,Chen:2022yre,Baranowski:2024ene,Baranowski:2024ysi}. 
Unfortunately, these methods do not scale well with the number of external legs which implies that their usefulness  for  computing next-to-next-to-next-to-leading order  (N$^3$LO) QCD corrections to  $N$-Jettiness 
soft functions for arbitrary $N$ is far from obvious.

To tame this complexity in computations for operators involving more than two Wilson lines in Ref.~\cite{Buonocore:2026yai} we introduced a novel method for calculating  the $N$-Jettiness soft function and applied it to the semi-numerical evaluation of the two-loop soft function for processes involving multiple hard directions. The method provides fast and accurate numerical results at NNLO where its efficiency 
is either comparable to or better than  the efficiency of earlier  approaches  at this perturbative order~\cite{Agarwal:2024gws,Bell:2023yso}.
However, its major advantage is that 
the approach of Ref.~\cite{Buonocore:2026yai} offers a clear path towards extending 
calculations of the $N$-Jettiness soft function to N$^3$LO, a feature that none of the earlier approaches can claim.
In this article, we take the first step to pursue this extension by computing the $0$-Jettiness soft function through three loops in QCD.

A central observation of this work is that, within the representation developed in Ref.~\cite{Buonocore:2026yai}, the treatment of infrared singularities at three loops becomes substantially simpler than suggested by the perturbative order of the calculation. More precisely, the method establishes that all $1/\epsilon$ poles in the computation of the \emph{dipole} terms in the $N$-Jettiness soft function can be easily isolated and handled analytically by introducing an inclusive variant of the $N$-Jettiness function, leaving behind a finite remainder that is significantly simpler to evaluate. The computation of the finite remainder at N$^3$LO involves the cancellation of infrared singularities that appear at intermediate stages. However, it can be organized in such a way that the calculation becomes effectively equivalent to a next-to-leading-order QCD one. The relevant singular limits can therefore be isolated using comparatively simple local subtraction terms without requiring the elaborate constructions that are commonly associated with higher perturbative orders.

This observation has direct consequences for the numerical evaluation of the soft function. After subtraction, the pole structure in the dimensional regulator can be isolated analytically and the remaining phase-space integrals can be computed with standard numerical techniques. The resulting procedure provides accurate control over the multi-dimensional phase space at third perturbative order.

We foresee that such  simplifications will be especially   relevant for applications beyond the $0$-Jettiness case. For soft functions involving three or more hard directions, the number of kinematic invariants and color structures increases rapidly, making fully analytic calculations increasingly difficult. By contrast, similarly to conventional infrared subtraction methods, the present framework treats the dependence on the Wilson-line geometry numerically, while preserving an analytic treatment of the singular terms. Therefore, the observed reduction of the complexity of the calculation to an NLO-like subtraction problem suggests that the extension to the computation of the dipole contribution to the three-loop soft functions with more than two Wilson lines is realistic. Color structures beyond dipoles require special treatment which is left to future work.

The calculation presented in this paper provides a first explicit test of this strategy at three loops. Besides confirming the N$^3$LO $0$-Jettiness soft function computed in Ref.~\cite{Baranowski:2024vxg}, it establishes that the method remains stable and efficient at this perturbative order. Thus, it offers a realistic  path towards the computation of the multi-leg $N$-Jettiness soft functions at three loops. This constitutes an important ingredient for extending the phase-space slicing program~\cite{Catani:2007vq,Boughezal:2015dva,Gaunt:2015pea,Buonocore:2022mle,Abreu:2022zgo,Buonocore:2023rdw,Fu:2024fgj,Buonocore:2025ucn,Dong:2026uvw} to  the computation of N$^3$LO QCD  scattering cross sections for processes with final-state jets at the Large Hadron Collider (LHC), i.e. beyond 
the current state-of-the-art which is the production of color singlets~\cite{Cieri:2018oms,Billis:2021ecs,Camarda:2021ict,Chen:2021vtu,Chen:2022cgv,Neumann:2022lft,Chen:2022lwc,Campbell:2023lcy,Czakon:2026zhi,Chen:2026zmi,Gehrmann-DeRidder:2026edl}.

The remainder of the article is organized as follows. In Section~\ref{sec:0jet-NNNLO}, we review the method of Ref.~\cite{Buonocore:2026yai} and show how it separates the calculation into an analytic contribution and a numerical remainder. We evaluate the analytic contribution in Section~\ref{sec:incl}. For the numerical remainder, we develop two local subtraction schemes. Section~\ref{sec:obs-based-sub} introduces the observable-based scheme, and Section~\ref{sec:ME-based-sub} describes the matrix-element-based scheme. In Section~\ref{sec:results}, we present 
the result for the $0$-Jettiness soft function at N$^3$LO QCD and compare it with the earlier calculation of Ref.~\cite{Baranowski:2024vxg}. We summarize our findings and discuss directions for future work in Section~\ref{sec:conclusions}. Additional technical details are provided in three appendices.

\section{Structure of the calculation}
\label{sec:0jet-NNNLO}
We consider the production of a color singlet system with momentum $p_V^\mu$ and invariant mass $Q=\sqrt{p_V^2}$ at a hadron collider, and study the $0$-Jettiness variable $\Tau$. 
The object we wish to calculate is the soft function entering the leading-power factorization theorem that describes the differential distribution at small $\Tau$. It  is a matrix element of a soft operator defined by Wilson lines along the light-like directions $n^\mu = (1,0,0,1)$ and $\bar{n}^\mu=(1,0,0,-1)$, aligned with the two incoming partons $p_n^\mu$, $p_{\bar{n}}^\mu$ of the collision.
Its operator definition reads~\cite{Stewart:2010tn}
\begin{equation}\label{eq:soft_def}
    {\cal S}_{\Tau} (\ell) = \frac{1}{d_F}{\rm Tr}\left\{\langle
  0 | T\{{\boldsymbol Y}_{n} {\boldsymbol Y}_{\bar n} \}\,\delta(\ell-\TauHat)\,
  \bar{T}\{{\boldsymbol Y}_{\bar n}^{\dagger} {\boldsymbol Y}_{n}^{\dagger}\}| 0 \rangle\right \}\,,
\end{equation}
where the soft Wilson line ${\boldsymbol Y}_n$ is defined in terms of the soft gauge
field $A^{(s)}_a$ as~\cite{Bauer:2001yt}
\begin{equation}
{\boldsymbol Y}_{n_i}(x) = {\cal P}\exp\left\{i g_s\int_{-\infty}^0 ds\, n_i\cdot
    {\boldsymbol A}^{(s)}_i(x+n_i s)\right\}\,.
\end{equation}
In the above equation we used ${\boldsymbol A}_i^{(s)} \equiv {\boldsymbol T}^a_i\, A_a^{(s)}$, where  ${\boldsymbol T}_i$ is the color charge of parton $i$, with $n_i \in \{n,\bar n\}$.
The color-charge operator ${\boldsymbol T}^a$ is understood to be in the
adjoint (fundamental) representation of $SU(N_c)$ for gluon (quark)
initiated processes. The trace in Eq.~\eqref{eq:soft_def} is performed
over color indices and the normalization factor $d_F$ denotes the
dimension of the representation, i.e.~$d_F=N_c^2-1$ for
gluon-initiated reactions and $d_F=N_c$ for quark-initiated ones.
The operator $\TauHat$ acts on a given state
of $X_s$ soft particles $|X_s\rangle$ with  momenta $p^\mu_1,\dots,p^\mu_X$ by measuring the value of the $0$-Jettiness function $\Tau$ on the corresponding final state, namely
\begin{equation}
   \delta(\ell-\TauHat) |X_s\rangle = \delta(\ell-\Tau(p_1,p_2,\dots,p_X)) |X_s\rangle\,,
\end{equation}
where 
\begin{equation}
    \Tau(p_1,p_2,\dots,p_X) = \sum_{i=1}^X \min\{p_i\cdot n,p_i\cdot \bar{n}\}\,.
\end{equation}

It is more convenient to study Eq.~\eqref{eq:soft_def} in Laplace space, that is after performing  the integral transform
\begin{equation}
\label{eqn:LT-softfunc}
 \widetilde{\cal S}_{\Tau} (u) = \int_0^\infty d \ell \,e^{-u\ell} {\cal S}_{\Tau} (\ell) \,,
\end{equation}
since the UV divergences of $\widetilde{\cal S}_{\Tau}$ can be renormalized with a local, multiplicative $Z$ factor.  For the class of processes under consideration, the color structure of the soft function $\widetilde{\cal S}^{{\rm (R)}}_{\Tau}$ (and hence of the corresponding renormalization constant $Z$) is completely fixed by a single \textit{dipole} structure, implying that these quantities are both 
$\mathbb{C}$-numbers. Then we can write
\begin{equation}\label{eq:renormalization}
    \widetilde{\cal S}_{\Tau} = Z\,\widetilde{\cal S}^{{\rm (R)}}_{\Tau}\,,
\end{equation}
where $\widetilde{\cal S}^{{\rm (R)}}_{\Tau}$ denotes the renormalized soft function in Laplace space. The $\ell$-space counterpart is obtained via the inverse Laplace transform and it is denoted by ${\cal S}^{{\rm (R)}}_{\Tau}(\ell)$.
Eq.~\eqref{eq:renormalization} implies that $\widetilde{\cal S}^{{\rm (R)}}_{\Tau}$ acquires a dependence on a renormalization scale $\mu$ that is governed by the renormalization-group equation (RGE)
\begin{equation}
    \frac{\rmd \ln \widetilde{\cal S}^{{\rm (R)}}_{\Tau}}{\rmd \ln\mu} = -4 \Gamma_{\rm cusp} (\alpha_s(\mu))\ln(u e^{\gamma_E} \mu)+2\gamma_{\rm s}(\alpha_s(\mu))\,,
\end{equation}
where $\Gamma_{\rm cusp}$ and $\gamma_{\rm s}$ denote the cusp and soft anomalous dimensions, respectively, and $\gamma_E$ is the Euler-Mascheroni constant. The anomalous dimensions are both known at four loops~\cite{Henn:2019swt,Gehrmann:2026qbl}, while the boundary condition at $\mu =e^{-\gamma_E}/u$ is presently known through three loops~\cite{Baranowski:2024vxg}.
Each of the above quantities admits a perturbative expansion in the strong coupling, that we denote generically in powers of $\alpha_s(\mu)/(4\pi)$. To approach the computation of $\widetilde{\cal S}^{{\rm (R)}}_{\Tau}$, we note that its functional form is constrained because the soft function 
must satisfy the non-Abelian exponentiation theorem~\cite{Gatheral:1983cz,Frenkel:1984pz}. This allows us to write
\begin{equation}\label{eq:NAE}
    \ln\widetilde{\cal S}_{\Tau} (u) = \sum_{n=1}^{\infty} \frac{\alpha_s^n(\mu)}{(4\pi)^n}\,\tilde{s}_{\Tau}^{(n)}(u)\,,\quad \ln\widetilde{\cal S}^{{\rm (R)}}_{\Tau} (u) = \sum_{n=1}^{\infty} \frac{\alpha_s^n(\mu)}{(4\pi)^n}\,\tilde{s}_{\Tau}^{(R),\,(n)}(u)\,,
\end{equation}
where the quantities in the r.h.s. contain contributions of  the maximally-non-Abelian color structures (often called webs) that appear at the $n$-th perturbative order. The above equation implies that at each order in the $\alpha_s$ expansion one only needs to calculate such contributions while the rest of the soft function is fixed by the exponentiation of lower-order terms. 

In practice, the perturbative calculation of the maximally non-Abelian contributions in Eq.~\eqref{eq:NAE} can be carried out using the eikonal matrix elements of QCD. The contribution to the bare soft function $\tilde{s}_{\Tau}^{(n)}(u)$ is given by
\begin{equation}
    \label{eqn:sLT-definition}
    \tilde{s}_{\Tau}^{(n)}(u) = \sum_{m=1}^n \int \left(\prod_{i=1}^m[\rmd p_i]\right)\,{\cal M}^{(n-m)}_s(p_1,\dots,p_m)\,e^{-u\,\Tau(p_1,\dots,p_m)}.
\end{equation}
Here, the matrix element ${\cal M}^{(n-m)}_s(p_1,\dots,p_m)$ denotes the $(n-m)$-loop maximally-non-Abelian contribution\footnote{The matrix elements are stripped of factors $\alpha_s^n/(4\pi)^n$ and, unless explicitly shown, include symmetry factors for identical particles in the final state.} to the squared soft amplitude, which can be expressed in terms of the well-known eikonal functions~\cite{Catani:2019nqv,Dixon:2019lnw,Catani:2022hkb,DelDuca:2022noh,Zhu:2020ftr,Czakon:2022dwk}.
The single-parton phase-space measure is given by $[{\rm d} p] = {\rm d}^{d}p/(2 \pi)^{d-1} \delta(p^2)\theta(p^0)$ with $d = 4-2 \ep$.

We now focus on the computation of $\tilde{s}_{\Tau}^{(n)}$. Following the method introduced in Ref.~\cite{Buonocore:2026yai}, we consider the soft function for a simplified version of the observable, denoted as $\TauBar$, which 
is defined by calculating the maximally non-Abelian\footnote{It is crucial to define the inclusive observable at the level of the maximally non-Abelian contributions to ensure collinear safety.} contribution $\tilde{s}_{\Tau}^{(n)}$, at each perturbative order, with
 the observable $\Tau$ measured on the \textit{total} momentum of the soft radiation at a given perturbative order
\begin{equation}
    \label{eqn:tau0-inclusive}
    \TauBar(p_1,p_2,\dots,p_X)=
    \min\{p_{\rm tot}\cdot n,p_{\rm tot}\cdot \bar{n}\}\,,
\end{equation}
where 
\begin{equation}\label{eq:ptot}
    p_{\rm tot} \equiv \sum_{i=1}^{X} p_i\,.
\end{equation}
Since this soft function also satisfies the non-Abelian exponentiation theorem, 
it can be written in the same way as  Eq.~\eqref{eq:NAE}
\begin{equation}\label{eq:NAEinc}
    \ln\widetilde{\cal S}_{\TauBar} (u) = \sum_{n=1}^{\infty} \left ( \frac{\alpha_s(\mu)}{4\pi}\, \right )^n \; \tilde{s}_{\TauBar}^{(n)}(u)\,,\quad\ln\widetilde{\cal S}^{{\rm (R)}}_{\TauBar} (u) = \sum_{n=1}^{\infty} \left ( \frac{\alpha_s(\mu)}{4\pi} \right)^n \,\tilde{s}_{\TauBar}^{(R),\,(n)}(u).
\end{equation}
 A crucial property of $\widetilde{\cal S}^{{\rm (R)}}_{\TauBar}$, discussed in Ref.~\cite{Buonocore:2026yai}, is that it is related to its bare counterpart $\widetilde{\cal S}_{\TauBar}$ by the same renormalization constant $Z$ entering the renormalization of $\widetilde{\cal S}_{\Tau}$. This property is key for  simplifying the calculation of the  soft function. 
We can proceed in an iterative fashion as follows. At a given perturbative order $n$, we can build an approximation of the full soft function $\widetilde{\cal S}_{\Tau}$ defined in terms of the maximally non-Abelian building blocks $\tilde{s}_{\Tau}^{(k)}$ for $k\leq n-1$, and $\tilde{s}_{\TauBar}^{(n)}$ at the highest order. 
This approximation differs from the target soft function $\widetilde{\cal S}_{\Tau}$  by the finite difference
\begin{equation}
    \Delta \tilde{s}^{(n)}(u)=\Delta \tilde{s}^{(R),\,(n)}(u)\equiv \tilde{s}_{\Tau}^{(n)}-\tilde{s}_{\TauBar}^{(n)} \,.
\end{equation}
The quantity $\Delta \tilde{s}^{(n)}(u)$ is independent of $u$ and therefore only contributes to the boundary condition of the soft function and not to its anomalous dimension, which is fully determined by the inclusive counterpart.
Another important consequence is that, by construction, the quantity $\Delta \tilde{s}^{(n)}(u)$ is not affected by the UV renormalization, and hence it can be most easily extracted from the calculation in terms of bare quantities.
In the following sections, we will address the calculation of $\tilde{s}_{\TauBar}^{(n)}$ analytically and that of $\Delta \tilde{s}^{(n)}$ numerically.

\subsection{Analytic calculation of $\tilde{s}_{\TauBar}$ up 
to three loops }
\label{sec:incl}
Following Eq.~\eqref{eqn:sLT-definition}, the bare $\mathcal{O}(\alpha_S^n)$ contribution to the \textit{inclusive} $0$-Jettiness soft function reads
\begin{align}\label{eq:s-incl-explicit}
    s^{(n)}_{\TauBar}(\ell,\epsilon) =  \sum_{m=1}^n \int \left(\prod_{i=1}^m[\rmd p_i]\right)\,{\cal M}^{(n-m)}_s(p_1,\dots,p_m) \delta(\ell - \Tau(p_{\rm tot})) \,.
\end{align}
We computed this quantity through NNLO in Ref.~\cite{Buonocore:2026yai}. Extending the computation to the next perturbative order turns out to be straightforward. Making use of the fact that the inclusive version of the observable is insensitive to individual momenta of soft radiation, we can obtain it from the fully-differential soft function \cite{Li:2011zp}
\begin{align}\label{eq:stau0expr}
    s_{\TauBar}^{(n)}(\ell,\epsilon) &=
    \int  \rmd^d p_{\rm tot} \,  s_\text{F.D.}^{(n)}(p_{\rm tot},\eps) \, \delta(\ell - \Tau(p_{\rm tot}))\,,
\end{align}
where
\begin{align} \label{eq:DDSFdef}
    s_\text{F.D.}^{(n)}(p_{\rm tot},\eps) =\sum_{m=1}^n \int
    \left(\prod_{i=1}^m[\rmd p_i]\right)\,{\cal M}^{(n-m)}_{s}(p_1,\dots,p_m) \, \delta\!\left(p_{\rm tot} - \sum\nolimits_{r=1}^{m} p_r\right) \,.
\end{align}
The fully-differential soft function is available in the literature through three loops~\cite{Moult:2022xzt}. After integration over the light-cone components $w_{1,2} \equiv \{ n \cdot p_{\rm tot} , \bar{n} \cdot p_{\rm tot} \}$, we arrive at
\begin{align}
    s_{\TauBar}^{(n)}(\ell,\epsilon) 
    = 2 \frac{e^{\gamma_E \epsilon}}{\Gamma(1-\epsilon)}
   \frac{\ell^{-1-2n\epsilon}}{n \epsilon} \,
    \int_{0}^{1} \mathrm{d} x \, (1-x)^{-\epsilon} \,
    \frac{F^{T,b}_{n-1}(x,\epsilon)}{(1-x)^{2+(n-1)\epsilon}} \,,
\end{align}
where $F^{T,b}_{j}(x,\epsilon)$ can be found in  Eq.~(5.3) in Ref.~\cite{Moult:2022xzt}.\footnote{In practice, we obtain $F^{T,b}_{j-1}(x,\epsilon)$ by taking the coefficient w.r.t.~\texttt{asb}$^j$ of \texttt{FTb} defined in the file \texttt{fully.m} provided with \cite{Moult:2022xzt}.} 
We evaluate the finite integral over $x$, involving Harmonic polylogarithms \cite{Remiddi:1999ew} through weight five in terms of multiple zeta values through weight six. After performing the strong coupling and UV renormalization, using the dictionary provided in Appendix~\ref{app:transform} to switch to Laplace space, and keeping only the boundary term (by setting $L_u \to 0$), we obtain
\begin{align}
    \tilde{s}^{(R),\,(3)}_{\TauBar}\bigg\rvert_{L_u\to 0} = C_R \Bigg[ 
    C_A^2 & \bigg(-\frac{5211949}{13122} - \frac{258683}{4374}\pi^2 + \frac{3773}{2430}\pi^4 
        - \frac{12664}{25515}\pi^6 - \frac{41108}{243}\zeta_3 \nonumber \\
        & + \frac{1430}{27}\pi^2\zeta_3 - \frac{1072}{9}\zeta_3^2 + \frac{968}{9}\zeta_5\bigg) \nonumber \\
    + C_A n_f T_F & \left(\frac{825530}{6561} + \frac{71198}{2187}\pi^2 + \frac{2888}{1215}\pi^4 
        + \frac{25312}{81}\zeta_3 - \frac{184}{27}\pi^2\zeta_3 + \frac{32}{3}\zeta_5\right) \nonumber \\
    + C_F n_f T_F & \left(\frac{42727}{243} + \frac{385}{27}\pi^2 - \frac{152}{405}\pi^4 
        - \frac{3088}{81}\zeta_3 - \frac{112}{9}\pi^2\zeta_3 - \frac{448}{9}\zeta_5\right) \nonumber \\
        + n_f^2 T_F^2 & \left(\frac{1024}{6561} - \frac{784}{243}\pi^2 - \frac{1016}{1215}\pi^4 
        - \frac{15040}{243}\zeta_3\right)
    \Bigg] \,.
\end{align}

We note that the results of this section can be extended to the $N$-Jettiness case straightforwardly following what was done in Section 4.1 of Ref.~\cite{Buonocore:2026yai}.

\subsection{Numerical calculation of $\Delta \tilde{s}^{(3)}$}
\label{sec:deltaS}
Our goal is to compute  $\Delta \tilde{s}^{(3)}$ numerically, while using the analytical result for lower-order corrections~\cite{Kelley:2011ng,Hornig:2011iu,Monni:2011gb}.
After Laplace transform, the measurement function that enters
the phase-space integrals that we need to evaluate to calculate the difference between Eq.~\eqref{eqn:sLT-definition} and Eq.~\eqref{eq:s-incl-explicit} reads
\begin{equation}
    e^{-u \Tau(p_1,\dots,p_m)} - e^{-u \Tau(p_1+\dots+p_m)}\,, 
\end{equation}
with contributions with  $m=2$ (double-real virtual configurations) and  $m=3$ (triple-real configurations). The contribution with  $m=1$ (single-real double-virtual) vanishes identically because in this case there is no difference between inclusive and actual observable $\Tau$. We therefore write 
\begin{equation}~\label{eq:deltas3}
    \Delta  \tilde{s}^{(3)}(u) = \Delta  \tilde{s}^{(3,R)}(u) + \Delta  \tilde{s}^{(3,V)}(u)\,,
\end{equation}
where
\begin{align}\label{eq:rrr}
    \Delta  \tilde{s}^{(3,R)}(u) = \int [\rmd p_1]\,[\rmd p_2]\,[\rmd p_3] &{\cal M}_s^{(0)}(p_1,p_2,p_3) \left(e^{-u \Tau(p_1,p_2,p_3)} - e^{-u\Tau(p_1+p_2+p_3)}\right)\,,
\end{align}
and
\begin{equation}\label{eq:rrv}
    \Delta  \tilde{s}^{(3,V)}(u) = \int [\rmd p_1]\,[\rmd p_2] {\cal M}_s^{(1)}(p_1,p_2)\left(e^{-u \Tau(p_1,p_2)} - e^{-u \Tau(p_1+p_2)}\right)\,.
\end{equation}

In the above two equations, we denoted by ${\cal M}_s^ {(0)}(p_1,p_2,p_3)$ the maximally non-Abelian contribution to the tree-level triple-soft squared amplitude, computed in Refs.~\cite{Catani:2019nqv,Catani:2022hkb,DelDuca:2022noh}, and by ${\cal M}_s^{(1)}(p_1,p_2)$ the maximally non-Abelian contribution to the corresponding double-real correction at one loop, obtained from contracting the calculation of Refs.~\cite{Zhu:2020ftr,Catani:2021kcy,Czakon:2022dwk} with the tree-level double-soft currents and taking twice the real part. To simplify the notation, we also include in ${\cal M}_s^{(1)}(p_1,p_2)$ the one-loop UV counterterm arising from the strong coupling renormalization in the $\overline{\rm MS}$ scheme, proportional to the double-soft tree-level squared amplitude ${\cal M}_s^{(0)}(p_1,p_2)$. We will work in the Conventional Dimensional Regularization (CDR) scheme, according to which the real and virtual states and kinematics are $d$-dimensional.

While $\Delta \tilde{s}^{(3)}(u)$ is finite, individual contributions  $\Delta \tilde{s}^{(3,R)}(u)$ and $\Delta \tilde{s}^{(3,V)}(u)$ contain double poles in $\epsilon$. Hence, we have to design a subtraction scheme to perform the calculation numerically. These poles are manifest at the integrand level for $\Delta \tilde{s}^{(3,V)}(u)$, whereas  they appear after the phase-space integration in the case of $\Delta \tilde{s}^{(3,R)}(u)$. Importantly, the infrared structure of this calculation is that of a typical NLO calculation in QCD, which means a drop of two perturbative orders w.r.t.~the computation of the full soft function $\tilde{s}^{(3)}(u)$. We emphasize once again that the quantity $\Delta \tilde{s}^{(3)}(u)$ receives contributions from maximally non-Abelian color structures only, which at this order are
\begin{equation}\label{eq:deltaColDecomp}
    \Delta \tilde{s}^{(3)}(u) =  \Delta \tilde{s}_{C_R C_A^2}^{(3)}(u)+\Delta \tilde{s}_{C_R C_A T_F}^{(3)}(u)+\Delta \tilde{s}_{C_R C_F T_F}^{(3)}(u)+\Delta \tilde{s}_{C_R T_F^2}^{(3)}(u)\,,
\end{equation}
where $C_R = C_{F,A}$  in case of the quark and gluon soft functions, respectively.
We have developed two independent subtraction methods to compute the various contributions to Eq.~\eqref{eq:deltas3}, which we present in the following sections.

\section{Calculation of $\Delta \tilde{s}^{(3)}$: observable-based infrared subtraction}
\label{sec:obs-based-sub}
In this section we discuss the calculation of the quantity
$\Delta \tilde{s}^{(3)}$, using a subtraction approach based on a suitable projection of the $0$-Jettiness observable. The method presented here is an adaptation of the technique used in Ref.~\cite{Abreu:2026oxj}, and it can be readily applied to individual dipole contributions in processes with an arbitrary number of hard legs. We comment on this generalization at relevant points throughout the derivation. 

\subsection{Calculation of $\Delta \tilde{s}^{(3,R)}(u)$}
\label{subsec:deltaSR}
We start the discussion by examining the triple-real corrections given in Eq.~\eqref{eq:rrr}. We rewrite it by separating the $ggg$~\cite{Catani:2019nqv} and the $gq\bar{q}$~\cite{DelDuca:2022noh,Catani:2022hkb} final states as  
\begin{align}
    \Delta \tilde{s}^{(3,R)}(u) &= \int [\rmd p_1]\,[\rmd p_2]\,[\rmd p_3] \left(\frac{1}{3!}{\cal M}_{s,\,ggg}^{(0)}(p_1,p_2,p_3)+{\cal M}_{s,\,gq\bar{q}}^{(0)}(p_1,p_2,p_3)\right)\notag\\&\times\left(e^{-u \Tau(p_1,p_2,p_3)} -e^{-u \Tau(p_1+p_2+p_3)}\right)\,.
\end{align}
The divergences of $\Delta \tilde{s}^{(3,R)}(u)$ emerge from the phase-space integration, and eventually cancel against those of the double-real-virtual contribution~Eq.~\eqref{eq:rrv}. 

To make the cancellation manifest, we devise a local subtraction using the method recently formulated in Ref.~\cite{Abreu:2026oxj}. We start by observing that the singularities of $\Delta \tilde{s}^{(3,R)}(u)$ arise exclusively from configurations in which one of the three emissions is soft (or, in the case of the $gq\bar{q}$ channel, when the gluon is soft) and/or configurations in which two of the three emissions become collinear. To make it clear which 
partons can become unresolved and which cannot, it is convenient to 
split the phase space into three sectors by introducing a partition of unity by means of the \textit{sector partition functions} $\sigma_{ij}$,
\begin{equation}
    \sigma_{ij} \equiv \frac{\frac{1}{p_i\cdot p_j}}{\sum_{\{k m\}\in \Sigma}\frac{1}{p_k\cdot p_m}}\,,\quad \sum_{\{ij\}\in \Sigma}\sigma_{ij} = 1\,, \quad \Sigma\equiv\{\{12\},\{13\},\{23\}\}\,.
\end{equation}
It follows that each sector $\{ij\}$ has singularities when either $i$ or $j$ become soft, and when they are collinear to each other. Defining the parent momentum as $P_{ij}=p_i+p_j$, the singular limits correspond to configurations in which the parent propagator goes on shell, i.e. $P_{ij}^2=2p_i \cdot p_j = 0$.
In each sector, we now add and subtract the local counterterm using the observable
${\cal T}_0$
\begin{align}\label{eq:ct}
    \Delta \tilde s_{\{ij\}}^{(3,c.t.)}&(u) = \int [\rmd p_1]\,[\rmd p_2]\,[\rmd p_3] \sigma_{ij}\left(\frac{1}{3!}{\cal M}_{s,\,ggg}^{(0)}(p_1,p_2,p_3)+{\cal M}_{s,\,gq\bar{q}}^{(0)}(p_1,p_2,p_3)\right)\notag\\&\times\left(e^{-u \Tau(\bar{P}_{ij},p_k)} - e^{-u \Tau(p_1+p_2+p_3)}\right)\,,\quad k \ne i,j\,,
\end{align}
where $\bar{P}_{ij}$ denotes a suitable massless projection of the parent momentum. Its explicit form will be specified below when introducing the phase-space parametrization. At this stage, we only require that $P_{ij}\to\bar{P}_{ij}$ in each singular limit.
This leads to the definition of the \textit{subtracted} real correction as
\begin{align}\label{eq:rrr-sub}
    \Delta \tilde{s}^{(3,R)}(u) &- \!\!\!\sum_{\{ij\}\in \Sigma}\Delta \tilde s_{\{ij\}}^{(3,c.t.)}(u) \\&= \sum_{\{ij\}\in \Sigma}\int [\rmd p_1]\,[\rmd p_2]\,[\rmd p_3] \left(\frac{1}{3!}{\cal M}_{s,\,ggg}^{(0)}(p_1,p_2,p_3)+{\cal M}_{s,\,gq\bar{q}}^{(0)}(p_1,p_2,p_3)\right)\notag\\&\times\sigma_{ij}\,\left(e^{-u \Tau(p_1,p_2,p_3)} - e^{-u \Tau(\bar{P}_{ij},p_k)}\right)\,.\notag
\end{align}
 Since  singularities present in each sector are now regulated by the difference between the two measurement functions,  the subtracted real contribution in Eq.~\eqref{eq:rrr-sub} is finite as guaranteed by the infrared and collinear  safety of $\Tau$. We can then directly set $d=4$ in the phase-space measure and evaluate the above contribution with standard Monte-Carlo methods.

We are left with the need to 
compute the counterterm in Eq.~\eqref{eq:ct}; we will have to combine it with the double-real-virtual correction~Eq.~\eqref{eq:rrv} to cancel the poles in $\ep$. To proceed, we choose a phase-space parametrization that is aligned with the inclusive version of the observable in order to simplify the sampling during the integration.
For sector $\sigma_{ij}$, 
we parametrize the three-body phase space in terms of the phase space of the parent parton with momentum $P_{ij}$, and that of a parton with momentum  $p_k$. To simplify the notation, we henceforth denote the parent momentum by $P$. 
We start from the Sudakov parametrization 
\begin{equation}
    p_i^\mu = \alpha_i \frac{n^\mu}{2}  + \beta_i \frac{\bar{n}^\mu}{2} + p_{i,\perp}^\mu\,,
    \label{eq4.10}
\end{equation}
where $n = (1,0,0,1)$,  $\bar n = (1,0,0,-1)$, $p_{i,\perp} = (0, \vec{p}_{ti},0)$ and $p_{i,\perp}^2 = -\vec{p}^2_{ti}\equiv -p^2_{ti}$. This implies 
\be
[{\rm d} p_i] = \frac{1}{2 (2 \pi)^{d-1}}
\frac{{\rm d} \alpha_i}{\alpha_i} {\rm d}^{d-2} \vec{p}_{ti},
\label{eq4.11}
\ee
where we have used the on-shell condition  $p_i^2=0$ to fix
$\beta_i = p^2_{ti}/\alpha_i$. We then 
write 
\begin{eqnarray}
&[{\rm d} p_i ]& [{\rm d} p_j]
= {\rm d}^d P \; \delta^{(d)}(P - p_i -p_j) [{\rm d} p_i ] [{\rm d} p_j]\\ 
&=& \!\!\! {\rm d} \alpha \,{\rm d}
\beta \, {\rm d}^{d-2}\vec{K}_t
\frac{{\rm d} \alpha_i}{\alpha_i} \frac{{\rm d}^{d-2} \vec{p}_{ti} }{2 (2 \pi)^{d-1}}
\;
\frac{{\rm d} \alpha_j}{\alpha_j} 
\frac{{\rm d}^{d-2} \vec{p}_{tj}}{2 (2\pi)^{d-1}}
\delta(\alpha - \alpha_i - \alpha_j) 
\delta(\beta - \beta_i - \beta_j)
\delta^{(d-2)}(\vec{K}_t - \vec{p}_{ti}
- \vec{p}_{tj}
),\nonumber
\end{eqnarray} 
where we employed  the Sudakov decomposition of the parent momentum $P$  
\be
P = \alpha \frac{n}{2} + \beta \frac{\bar n}{2} + K_\perp, 
\ee
and used $K_\perp = (0,\vec{K}_t,0)$. Integrating over $\beta$ and $\alpha_j$, 
and using the fact that $\alpha_j = \alpha - \alpha_i \ge 0$
to perform the change of variables $\alpha_i = z \alpha$ with $ z \in [0,1]$, we obtain 
\be
\begin{split}
 [{\rm d} p_i ] [{\rm d} p_j]
=  \frac{ {\rm d} \alpha}{\alpha} \frac{ {\rm d} z }{z(1-z)}
{\rm d}^{d-2}\vec{K}_t
 \frac{{\rm d}^{d-2} \vec{p}_{ti} }{2 (2 \pi)^{d-1}}
 \frac{{\rm d}^{d-2} \vec{p}_{tj}}{2 (2\pi)^{d-1}} \; 
\delta^{(d-2)}(\vec{K}_t - \vec{p}_{ti}
- \vec{p}_{tj}
).
\label{eq4.13}
\end{split} 
\ee
To remove the remaining $\delta$-function  in a way that does not break the symmetry between $i$ and $j$, it is convenient to shift their transverse momenta as follows 
\be
\vec{p}_{ti} = z \vec{K}_t + \vec{r}_{ti},
\;\;\;
\vec{p}_{tj}= (1-z) \vec{K}_t + \vec{r}_{tj}.
\ee
The $\delta$-function in Eq.~(\ref{eq4.13}) then becomes $\delta^{(d-2)}(\vec{r}_{ti} + \vec{r}_{tj})$.  We integrate over $\vec{r}_{tj}$ and, denoting  
$\vec{r}_{ti} = \vec{r}_{t}$, we find 
\be
\begin{split}
 [{\rm d} p_i ] [{\rm d} p_j]
= \frac{ {\rm d} \alpha}{\alpha} \frac{ {\rm d} z }{z(1-z)}
{\rm d}^{d-2}\vec{K}_{t} \; 
 \frac{{\rm d}^{d-2} \vec{r}_{t}  }{( 2 (2 \pi)^{d-1})^2}.
\end{split} 
\ee
Given that singularities of the matrix element arise when $P^2 = 2 \,p_i \cdot p_j \to 0$, 
it is useful to evaluate this scalar 
product using the above parametrization. We find 
\be
P^2 = \frac{r^2_{t}}{z(1-z)}.
\ee
Hence, to ensure smooth $z \to 0$ and 
$z \to 1$ limits, we rescale $\vec{r}_{t}= \vec{Q}_{t} z (1-z)$ and find 
\be
\begin{split}
 [{\rm d} p_i ] [{\rm d} p_j]
= \frac{1}{4}\frac{{\rm d} \alpha}{\alpha} \, {\rm d} z \; ( z(1-z) )^{1-2\ep} \; 
\frac{{\rm d}^{d-2}\vec{K}_{t}}{(2 \pi)^{d-1}}
 \frac{{\rm d}^{d-2} \vec{Q}_{t} }{(2 \pi)^{d-1}}.
\end{split} 
\ee
Finally, separating angular and radial integrations in the transverse space and using 
\be
\label{eq:kt2}
K_t^2 = \alpha \beta - Q_t^2 z(1-z),
\ee
to trade integration over $K_t^2$
for the integration over $\beta$, 
we obtain
\begin{align}
    [\rmd p_i]\,[\rmd p_j]  = \frac{1}{16} \frac{\rmd^{2-2\epsilon} \Omega_{\vec{Q_t}}}{(2\pi)^{3-2\epsilon}}\,\frac{\rmd^{2-2\epsilon} \Omega_{\vec{K}_t}}{(2\pi)^{3-2\epsilon}} \,
    \frac{\rmd Q_t^2}{(Q_t^2)^{\epsilon} }  \, \rmd\alpha \,\rmd\beta\, (\alpha\,\beta - Q_t^2 z (1-z))^{-\epsilon} \rmd z \; 
    ( z  \,(1-z) )^{1-2\epsilon}\,.
    \label{eq4.20}
\end{align}
In this parametrization, the singular limit corresponds to $P^2=Q_t^2 z(1-z) \to 0$, i.e. $Q_t^2\to0$ or $z\to0,1$. Therefore, it is natural to define the massless projection by a rescaling of the transverse components
\begin{equation}
\label{eq:Pbar}
\bar{P}= \alpha \frac{n}{2} + \beta \frac{\bar n}{2} + \bar{K}_\perp, \quad  \bar{K}_\perp = \sqrt{\alpha\beta} \left(0,\frac{\vec{K}_t}{K_t},0\right)\,.
\end{equation}
For the spectator momentum $p_k$, we write 
\be
[{\rm d} p_k] 
= \frac{1}{4} 
\frac{ {\rm d} \alpha_k}{\alpha_k}   
\left ( p_{tk}^2 \right )^{-\ep}
{\rm d} p_{tk}^2 \; 
\frac{\rmd^{2-2\epsilon}  \Omega_{\vec p_{tk}}}{(2 \pi)^{d-1}} 
= \frac{1}{8} \frac{{\rm d} \rho}{\rho}
\left ( p_{tk}^2 \right )^{-\ep}
{\rm d} p_{tk}^2 \; 
\frac{\rmd^{2-2\epsilon}  \Omega_{\vec p_{tk}}}{(2 \pi)^{d-1}}, 
\label{eq4.22}
\ee
where we have employed  the on-shell condition  $\beta_k = p_{tk}^2/\alpha_k$
and then in the final step used $\alpha_k = p_{tk} \sqrt{\rho}$. We note that the rapidity of parton $k$ 
is given by $1/2\ln \rho$.

The matrix element and the $0$-Jettiness
observable depend on scalar products 
between $\vec{Q}_t$ and $\vec{K}_t$, 
as well as scalar products between 
$\vec{p}_{tk}$ and $\vec{Q}_t$ and 
$\vec{K}_t$.
Hence, it is convenient to choose the 
reference frame in such a way that 
$\vec K_t$ is aligned with the $x$-axis, 
$\vec p_{tk}$ is in the $x-y$ plane and 
$\vec Q_t$, additionally, 
has a non-vanishing projection onto
the $-2\ep$ part of the transverse space.
The corresponding parametrization of the momenta in $d$ dimensions reads
\begin{align}
    & K_\perp^\mu = K_t n_x^\mu , 
    \;\;\;\; Q_\perp^\mu = Q_t ( \cos \theta \, n_x^\mu + 
    \sin \theta \,  \cos \xi \, n_y^\mu  + \sin \theta \, \sin \xi \,n_{\ep}^\mu),
  \label{eq:moms-Q} \\
& p_k^\mu = p_{tk} 
\left ( 
\sqrt{\rho}  \frac{n^\mu}{2} 
+ \frac{1}{\sqrt{\rho}} 
\frac{\bar n^\mu}{2}
+ \cos \phi \, n_x^\mu + \sin \phi \, 
n_y^\mu
\right ).
\label{eq:moms-p3}
\end{align}
For the sake of completeness, we also 
write momenta $p_{i,j}$
\begin{equation}
\begin{split}
p_i & =  z 
\left ( \alpha \frac{n}{2}
+ \frac{( \vec{K}_t + (1-z) \vec{Q}_t)^2}{\alpha}
\frac{\bar n}{2} 
+ K_\perp^\mu + (1-z) Q_\perp^\mu 
\right ),
\\
p_j & = (1-z) 
\left ( \alpha \frac{n}{2}
+ \frac{( \vec{K}_t -z \vec{Q}_t) ^2}{\alpha}
\frac{\bar n}{2} 
+ K_\perp^\mu - z Q_\perp^\mu 
\right ).
\end{split}
\label{eq4.24}
\end{equation}

The elements of the angular measures
in Eqs.~\eqref{eq4.20},~\eqref{eq4.22}
that should be used with this parametrization 
read 
\begin{align}
   &  \rmd^{2-2\epsilon}\Omega_{\vec{Q}_t} \to \frac{2\pi^{-\epsilon}}{\Gamma(-\epsilon)}\, \sin^{-2\epsilon}(\theta) d\theta \, \sin^{-1-2\epsilon}(\xi) \; d\xi\,,\quad \rmd^{2-2\epsilon} \,\Omega_{\vec{K}_t} \to \frac{2\pi^{1-\epsilon}}{\Gamma(1-\epsilon)}\,,
   \\
   &  \rmd^{2-2\epsilon} \Omega_{\vec{p}_{tk}} = \frac{2\pi^{1/2-\epsilon}}{\Gamma(1/2-\epsilon)}\sin^{-2\epsilon}(\phi) d\phi\,.
\end{align}

The three-parton phase-space parametrization described above contains  nine variables.  Given that the 
matrix elements  and the $0$-Jettiness  are homogeneous functions of momenta $p_{i,j,k}$, we can integrate over one of the variables that set the overall 
``energy'' scale for all momenta. We 
choose the transverse momentum of 
parton $k$ to do that. Since $p_k \sim 
p_{tk}$ already, we need to ensure that 
momenta $p_{i,j}$ scale accordingly. 
Since $K_t = (\alpha \beta - Q_t^2 z (1-z))^{1/2}$,
this is achieved if we change variables 
as follows $\alpha \sim p_{tk}$, 
$\beta \sim p_{tk}$, $Q_t \sim p_{tk}$.
Upon this rescaling,  
the matrix elements should scale as $p_{tk}^{-6}$ and the $0$-Jettiness 
function as $p_{tk}$.  As we will 
explain shortly, this allows us to 
integrate over $p_{tk}$ in a straightforward way.

Another important feature of 
the eikonal function that allows us to isolate the dependence on yet another variable is its invariance under a rescaling of $n$ and $\bar n$ which 
keeps the product $n \bar n$ fixed.
To this end, rescaling  $\alpha$ with 
$\sqrt{\rho}$ and $\beta$ with $1/\sqrt{\rho}$ leads to formulas for the expansion of $p_{k,i,j}$ that 
are the same as in Eq.~\eqref{eq:moms-p3} and Eq.~\eqref{eq4.24} except that 
the light-cone momenta are now 
$n \sqrt{\rho}$ and $\bar n / \sqrt{\rho}$. Hence, if we use the 
rescaled light-cone momenta to compute 
the matrix element, the dependence on 
$\rho$ should disappear there completely. 
Thus,  the full change of variables 
that makes explicit the homogeneous scaling of the 
matrix element and $\Tau$ with $p_{tk}$
and the independence of  the matrix element on $\rho$ reads 
\begin{align}
 \alpha\to p_{tk} \sqrt{\rho} \zeta\,,\quad \beta\to p_{tk}\frac{\eta}{\sqrt{\rho}}\,,\quad Q_t^2\to p_{tk}^2 \chi\,.
\end{align}

To be more specific, under this rescaling the dependence on $p_{tk}$ of the integrand becomes 
\begin{align}
     &\left.\left(\frac{1}{3!}{\cal M}_{s,\,ggg}^{(0)}(\hat{p}_1,\hat{p}_2,\hat{p}_3)+{\cal M}_{s,\,gq\bar{q}}^{(0)}(\hat{p}_1,\hat{p}_2,\hat{p}_3)\right)\,\sigma_{ij}\right|_{\mu^2\to 1}\notag\\&\qquad\qquad\times \frac{\mu^{6\epsilon}}{p_{tk}^6}\left(e^{-u \,p_{tk}\Tau(\hat{\bar{P}},\hat{p}_{k})} - e^{-u \,p_{tk}\Tau(\hat{P}+\hat{p}_k)}\right)\,,
\end{align}
where we denote by $\hat{p}_i,\hat{P},\hat{\bar{P}}$ the rescaled momenta with $p_{tk}\to 1$, and we have written explicitly the dependence of the integrand on the renormalization scale $\mu$. In the phase-space measure, this rescaling amounts to replacing
\begin{equation}\label{eq:rescaled-ps}
    \frac{(Q_t^2)^{-\epsilon} \rmd Q_t^2\rmd\alpha \,\rmd\beta}{(\alpha\,\beta - Q_t^2 z (1-z))^{\epsilon}} \to p_{tk}^{4 - 4\ep}  \,\frac{\chi^{-\epsilon}\,\rmd\chi}{(\zeta\eta-\chi \,z\,(1-z))^{\epsilon}} \,\rmd \zeta\,\rmd \eta\,.
    \end{equation}
We split the measurement difference by adding and subtracting the inclusive observable evaluated with the projected parent momentum $\hat{\bar{P}}$:
\begin{align}
 \mathcal W_1
 &=e^{-u p_{tk}\Tau(\hat{\bar P},\hat p_k)}
   -e^{-u p_{tk}\Tau(\hat{\bar P}+\hat p_k)},\notag\\
 \mathcal W_2
 &=e^{-u p_{tk}\Tau(\hat{\bar P}+\hat p_k)}
   -e^{-u p_{tk}\Tau(\hat P+\hat p_k)}.
 \label{eq:measurement-split}
\end{align}
The original measurement difference equals $\mathcal W_1+\mathcal W_2$.
The second contribution is finite and can be integrated together with the subtracted real. For the specific case of $0$-Jettiness it vanishes identically as the observable depends only on the light components and, hence, does not distinguish $P$ and $\bar{P}$. This separation is, however, important for the generic $N$-jet case.

In the following, we focus on the contribution proportional to
$\mathcal W_1$; we  denote it by $\Delta \tilde s_{\{ij\}}^{(3,c.t.,1)}$.
The contribution proportional to $\mathcal W_2$ is denoted by
$\Delta \tilde s_{\{ij\}}^{(3,c.t.,2)}$, so that
$\Delta \tilde s_{\{ij\}}^{(3,c.t.)}=\Delta \tilde s_{\{ij\}}^{(3,c.t.,1)}
+\Delta \tilde s_{\{ij\}}^{(3,c.t.,2)}$.
To prepare the combination with the virtual contribution, we identify a common parametrization of the reduced two-emission phase
space. We denote the two reduced momenta by $q_1=p_k$ and
$q_2=\bar P_{ij}$, and write
\begin{align}
 q_1^\mu &= \lambda\left(
    \sqrt\rho\,\frac{n^\mu}{2}
   +\frac{1}{\sqrt\rho}\,\frac{\bar n^\mu}{2}
   +\cos\phi\,n_x^\mu+\sin\phi\,n_y^\mu\right),
 \notag\\
 q_2^\mu &= \lambda\left(
    \zeta\sqrt\rho\,\frac{n^\mu}{2}
   +\frac{\eta}{\sqrt\rho}\,\frac{\bar n^\mu}{2}
   +\sqrt{\zeta\eta}\,n_x^\mu\right),
 \label{eq:common-reduced-momenta}
\end{align}
where $\lambda=p_{tk}$. These are the same reduced momenta that enter the
contribution proportional to $\mathcal W_1$. In particular, they do not
depend on the splitting variables.

We define the dimensionless measurement functions
\begin{equation}
 A=\Tau(\hat q_1,\hat q_2),\qquad
 B=\Tau(\hat q_1+\hat q_2),\qquad \hat q_{1,2}=q_{1,2}/\lambda.
 \label{eq:reduced-measurements}
\end{equation}
Taking into account the factor $p_{tk}^{1-2\epsilon}\rmd p_{tk}$
from the spectator phase space, the integral over the common scale is
\begin{align}
 \int_0^\infty\frac{\rmd p_{tk}}{p_{tk}}
 \left(\frac{\mu}{p_{tk}}\right)^{6\epsilon}\mathcal W_1
 &=-\Gamma(-6\epsilon)(\mu u)^{6\epsilon}
       \left(B^{6\epsilon}-A^{6\epsilon}\right)
 \equiv\mathcal F_6(A,B;\epsilon).
 \label{eq:ptkint}
\end{align}
For later use, it is convenient to define the complete scale weight
for a general exponent $a\epsilon$:
\begin{align}
 \mathcal F_a(A,B;\epsilon)
 &\equiv\int_0^\infty\frac{\rmd\lambda}{\lambda}
       \left(\frac{\mu}{\lambda}\right)^{a\epsilon}
       \left(e^{-u\lambda A}-e^{-u\lambda B}\right)
 \notag\\
 &=G_a(\epsilon)\left(B^{a\epsilon}-A^{a\epsilon}\right),
 \qquad
 G_a(\epsilon)=\frac{\Gamma(1-a\epsilon)}{a\epsilon}
                   (\mu u)^{a\epsilon}.
 \label{eq:complete-scale-weight}
\end{align}
The scale weight is regular as $\epsilon\to0$. Its expansion through
$\mathcal O(\epsilon^2)$ is needed when it multiplies a kernel with
double poles. We retain this weight explicitly when combining the
counterterm and virtual contributions, and use the canonical Laplace
scale $\mu=e^{-\gamma_E}/u$ when displaying the finite result below.

After integrating out $p_{tk}$, we are left with eight phase-space variables $\rho$, $\phi$, $\theta$, $\zeta$, $\chi$, $\eta$, $z$, $\xi$. The remaining integrations are handled numerically as follows. In our parametrization, the possible singularities of the integral arise from $z\to 0,1$ (corresponding to soft divergences in cases where the parton becoming soft is a gluon), $\chi \to 0$ (corresponding to the two correlated partons in the $\{ij\}$ sector becoming collinear), and $\xi\to 0$ and $\xi\to \pi$, where the $\xi$ angle encodes the extra-dimensional degrees of freedom in our parametrization. We stress that the latter is an unphysical singularity but it must be handled consistently in the $\epsilon$ expansion. We then map the integration domain to the unit hypercube by using (for the angles $\theta$ and $\phi$ this requires a trivial rescaling)
\begin{equation}
\label{eq:changeVars}
    \eta\to \frac{w}{1-w}\,,\quad\zeta\to \frac{x}{1-x}\,,\quad \chi = \frac{r^2}{(1-r)^2}\,,\quad \cos\xi=2 v -1\,,\quad r,v,w,x\in [0,1]\,,
\end{equation}
The singular endpoints listed above are mapped to the integration
boundary. The physical domain also requires
$\zeta\eta-\chi z(1-z)\geq0$; this constraint is included in the
Jacobian below. We write
\begin{align}
 \Delta \tilde s_{\{ij\}}^{(3,c.t.,1)}(u)
 &=\int\rmd\Phi_{\rm red}\,
       \mathcal I_{\{ij\},\epsilon}(x,w,\phi)
       \mathcal F_6(A,B;\epsilon),
 \label{eq:ctr_res}\\
 \rmd\Phi_{\rm red}
 &\equiv\rmd x\,\rmd w\,\frac{\rmd\rho}{\rho}\,\rmd\phi.
 \label{eq:reduced-measure}
\end{align}
For each sector, the integrated kernel is defined by
\begin{align}
 \mathcal I_{\{ij\},\epsilon}(x,w,\phi)
 &=\int\rmd r\,\rmd z\,\rmd\theta\,\rmd v\;
       J_{\{ij\},\epsilon}(r,z,\theta,v;x,w,\phi)
 \notag\\
 &\quad\times\sigma_{ij}(r,z,\theta,v;x,w,\phi)
       \mathcal M^{(0)}_{\{ij\},\epsilon}(r,z,\theta,v;x,w,\phi).
 \label{eq:integrated-sector-kernel}
\end{align}
Here $\mathcal M^{(0)}_{\{ij\},\epsilon}$ denotes the combination of
partonic channels and identical-particle factors in Eq.~\eqref{eq:ct},
expressed in the variables of the chosen sector. The Jacobian includes
the remaining normalization and phase-space factors, including the
change from $\xi$ to $v$, but excludes the scale integral contained in
$\mathcal F_6$. The matrix element and sector function are independent
of $\rho$ in this two-line problem, so the $\rho$ dependence enters
only through $A$ and $B$.

The sector partition function must remain inside the splitting integral.
Although $\sum_{\{ij\}}\sigma_{ij}=1$ on the original three-emission
phase space, the sector maps produce different reduced configurations.   
This identity therefore does not remove the sum of integrated sector
kernels at fixed reduced momenta.

The integration over the splitting variables $r,z,\theta,v$ is organized
using plus distributions $\cL_k$. We isolate singular contributions
by means of the expansion
\begin{equation}
    \label{eqn:plus-dist-exp}
    X^{-1-n\epsilon} = -\frac{\delta(X)}{n\epsilon} + \sum_{k=0}^{\infty} \frac{(-n \epsilon)^k}{k!}\cL_k(X)\,,
\end{equation}
where $X\in \{z,1-z,r,v,1-v\}$ and the action of $\cL_k$ on a regular test-function $f$ is defined as
\begin{align}
  \int_0^1 \mathrm{d} X \, \cL_k(X)\, f(X)
  &\equiv \int_0^1 \mathrm{d} X \, \frac{\ln^k(X)}{X}\,[f(X)-f(0)]\,.
\end{align}
We can now expand the resulting integrand in $\epsilon$ and integrate numerically term-by-term in the $\epsilon$ expansion using a Monte-Carlo integrator~\cite{Hahn:2004fe}.

We stress the importance of using the massless projected momentum $\bar{P}$ which does not depend on the splitting variables. In the following section we parametrize the virtual term and formulate the local pole-cancellation condition for its combination with the integrated counterterm at fixed two-emission kinematics.

\subsection{Calculation of $\Delta \tilde{s}^{(3,V)}(u)$}
\label{sec:virt}
The term $\Delta \tilde{s}^{(3,V)}(u)$ describes a one-loop correction to the 
emission of either two gluons or a $q \bar q$ pair. We write it as
\begin{align}\label{eq:rrv-int}
    \hspace{-0.28cm}\Delta \tilde{s}^{(3,V)}(u) &= \int [\rmd p_1]\,[\rmd p_2]\left(\frac{1}{2!} {\cal M}_{s,\,gg}^{(1)}(p_1,p_2)+{\cal M}_{s,\,q\bar{q}}^{(1)}(p_1,p_2)\right) \left(e^{-u \Tau(p_1,p_2)} -e^{-u \Tau(p_1+p_2)}\right).
\end{align}
In contrast to the triple-real contribution discussed in the previous section, in this case the phase-space integration does not lead to additional IR singularities, since the difference between measurement functions vanishes in all possible singular limits of the integrand. We can therefore perform a Laurent expansion in $\epsilon$ at the integrand level. The explicit poles of the virtual matrix element must still be combined with those of the integrated counterterm.

To this end, we use the Sudakov decomposition of momenta $p_{i,j}$ as 
in Eq.~(\ref{eq4.10}) and the corresponding 
phase-space elements as in Eq.~(\ref{eq4.11}). We then rescale
\be
\;\;\; \alpha_i = p_{ti} \sqrt{\rho_i},
\;\;\;
\;\;\; \alpha_j = p_{tj} \sqrt{\rho_j}, 
\ee
followed by 
\be
\rho_i =\rho, \;\;\; \rho_{j} = \rho h, 
\;\;\; p_{tj} = p_{ti} r_t.
\ee
We find 
\be
[{\rm d} p_i]
[{\rm d} p_j] = \frac{1}{4} 
\frac{{\rm d} \rho}{\rho} p_{ti}^{3-4\ep} {\rm d} p_{ti} \;
\frac{{\rm d} h}{h} \;  r_t^{1-2\ep} 
{\rm d} r_t  \; 
\frac{\rmd^{2-2\epsilon} \Omega_{\vec{p}_{ti}}}{2 (2\pi)^{d-1} }\frac{\rmd^{2-2\epsilon} \Omega_{\vec{p}_{tj}}}{2 (2\pi)^{d-1} },
\label{eq4.52}
\ee
and 
\be
\begin{split} 
& p_i^\mu = p_{ti} 
\left ( \sqrt{\rho} \; \frac{n^\mu}{2}
+ \frac{1}{\sqrt{\rho}} \; \frac{\bar n^\mu}{2}
+ n^\mu_{i,\perp}
\right ),
\\
& p_j^\mu = r_t  \, p_{ti} 
\left ( \sqrt{\rho \, h} \; \frac{n^\mu }{2}
+ \frac{1}{\sqrt{\rho \, h}} \; \frac{\bar n^\mu }{2}
+ n^\mu _{j,\perp}
\right ).
\end{split}
\ee

The matrix element and the $0$-Jettiness 
function are homogeneous functions  of 
parton momenta. This implies that 
the dependence on $p_{ti}$ factorizes 
and  the integral over $p_{ti}$ can be 
performed.  Furthermore, for reasons 
explained in the previous section, 
the matrix element does not depend on 
the variable $\rho$ whereas the $0$-Jettiness function does. 
Finally, the matrix element depends on 
the scalar product of $n_{i,\perp}$ 
and $n_{j,\perp}$ only. Parametrizing 
this dependence by an angle $\phi$, 
we can replace angular measures in 
Eq.~(\ref{eq4.52}) with
\be
\frac{\rmd^{2-2\eps} \Omega_{\vec{p}_{ti}}}{2 (2\pi)^{d-1} }\frac{\rmd^{2-2\eps} \Omega_{\vec{p}_{tj}}}{2 (2\pi)^{d-1} }
\to  \left ( 
\frac{\Omega^{(2-2\eps)}}{2 (2\pi)^{d-1} }
\right )^2
\; 
\frac{\Gamma(1-2\ep)}{
2^{-2\ep} \Gamma^2(1/2-\ep)
} \; \sin^{-2\ep} \phi \; {\rm d} \phi\,,\quad \Omega^{(2-2\eps)} = \frac{2\pi^{1-\epsilon}}{\Gamma(1-\epsilon)} \,.
\ee
The virtual phase space above is parametrized by the transverse
momentum ratio $r_t=p_{tj}/p_{ti}$ and the rapidity ratio
$h=\rho_j/\rho_i$. Its variables are related to those in
Eq.~\eqref{eq:common-reduced-momenta} by
\begin{equation}
 \zeta=r_t\sqrt h,\qquad \eta=\frac{r_t}{\sqrt h},
 \qquad
 r_t=\sqrt{\zeta\eta},\qquad h=\frac{\zeta}{\eta}.
\end{equation}
The corresponding Jacobian satisfies
\begin{equation}
 \frac{\rmd h}{h}\,r_t^{1-2\epsilon}\rmd r_t
 = (\zeta\eta)^{-\epsilon}\rmd\zeta\,\rmd\eta.
\end{equation}
We then use $\zeta=x/(1-x)$ and $\eta=w/(1-w)$ in both the real-emission
counterterm and the virtual contribution. 
The sector contributions are expressed in the same reduced momenta
before being added to the virtual term. For the $ggg$ channel, permutation
symmetry makes the three pair sectors equivalent after relabelling. One
can therefore evaluate a single sector and multiply it by three, while
retaining the original $1/3!$ factor. This is a consequence of permutation
symmetry, rather than a replacement of the sector partition function by
unity. For the $gq\bar q$ channel the three sectors must instead be
assigned to their reduced flavour channels: the $q\bar q$ pair maps to
a gluon parent, whereas the $gq$ and $g\bar q$ pairs map to a quark and
an antiquark parent, respectively.

For identical reduced gluons, we symmetrize the integrated
counterterm under $q_1\leftrightarrow q_2$. At the level of a density with
respect to $[\rmd q_1][\rmd q_2]$, this means replacing it by the average
of its two orderings. This does not change the integral, since the
two-emission measurement is symmetric. In the variables of
Eq.~\eqref{eq:common-reduced-momenta}, exchange of the two momenta induces
\begin{equation}
 \lambda'=\lambda\sqrt{\zeta\eta},\qquad
 \rho'=\rho\,\frac{\zeta}{\eta},\qquad
 \zeta'=\frac1\zeta,\qquad\eta'=\frac1\eta,
\end{equation}
together with the corresponding change of transverse orientation.
The last two transformations become $x'=1-x$ and $w'=1-w$.
At nonzero $\epsilon$, the exchange must act on the complete density,
including its Jacobians and scale-dependent measurement factors.
It cannot be imposed as an unweighted symmetry of an arbitrarily
stripped kernel.

We denote by $\mathcal V^{\rm bare}_\epsilon$ the bare virtual kernel
and by $\mathcal U_\epsilon$ the coupling-renormalization kernel, both
written in the common reduced variables. The amplitudes in
Eq.~\eqref{eq:rrv-int} include both contributions. All remaining
normalization and phase-space factors are included in these kernels.
After integration over $p_{ti}$, the virtual contribution is
\begin{equation}
 \Delta\tilde s^{(3,V)}
 =\int \rmd\Phi_{\rm red}\,
 \left[\mathcal V^{\rm bare}_\epsilon\,\mathcal F_6
       +\mathcal U_\epsilon\,\mathcal F_4\right].
 \label{eq:virt_res}
\end{equation}
For the convention $a_s=\alpha_s/(4\pi)$, coupling renormalization of
the order-$a_s^2$ contribution gives
\begin{equation}
 \mathcal U_\epsilon=-\frac{2\beta_0}{\epsilon}\,
       \mathcal B_\epsilon,
 \qquad
 \beta_0=\frac{11}{3}C_A-\frac43T_F n_f,
 \label{eq:coupling-counterterm-kernel}
\end{equation}
where $\mathcal B_\epsilon$ includes the lower-order kernel and the
dimensional-normalization factors appropriate to the chosen coupling
convention. This counterterm carries the scale dependence
$\mu^{4\epsilon}/\lambda^4$, whereas the bare virtual contribution
scales as $\mu^{6\epsilon}/\lambda^{4+2\epsilon}$.

Combining Eqs.~\eqref{eq:ctr_res} and~\eqref{eq:virt_res}, we obtain
\begin{align}
 \Delta\tilde s^{(3,V)}
 +\sum_{\{ij\}}\Delta \tilde s_{\{ij\}}^{(3,c.t.,1)}
 &=\int\rmd\Phi_{\rm red}\,
 \left\{\mathcal H_\epsilon\,\mathcal F_6
       +\mathcal U_\epsilon
          \left[\mathcal F_4-\mathcal F_6\right]\right\},
 \label{eq:combined-counterterm-virtual}
 \\
 \mathcal H_\epsilon
 &\equiv\mathcal V^{\rm bare}_\epsilon
      +\mathcal U_\epsilon
      +\sum_{\{ij\}}\mathcal I_{\{ij\},\epsilon}.
 \label{eq:observable-independent-kernel}
\end{align}
The sector sum includes the required flavour channels and the reduced
momentum ordering just described. For $0$-Jettiness, the contribution
proportional to $\mathcal W_2$ vanishes, so the superscript $1$ on the
counterterm can be omitted. For generic $N$-Jettiness, that finite
contribution is included in the subtracted real correction instead.

Local cancellation of the infrared poles is the statement that the
Laurent coefficients
\begin{equation}
 [\mathcal H_\epsilon]_{\epsilon^{-2}}=0,
 \qquad
 [\mathcal H_\epsilon]_{\epsilon^{-1}}=0
 \label{eq:local-pole-cancellation-criterion}
\end{equation}
vanish at fixed reduced kinematics, after the integration over the
splitting variables and the required sector and channel sums. Establishing these
identities is a required consistency check of the construction, before the observable-dependent integration
over $\rho$. Once they hold, the common measurement and
the resolved phase space can be evaluated in four dimensions.
While the conditions in Eq.~\eqref{eq:local-pole-cancellation-criterion} should hold based on general results of cancellation of infrared singularities, we have explicitly verified them numerically by performing the integral over the splitting variables at a fixed point $\Phi_{\rm red}$ in the reduced phase space for different choices of  $\Phi_{\rm red}$.

The second term in Eq.~\eqref{eq:combined-counterterm-virtual} is finite.  At the canonical scale $\mu=e^{-\gamma_E}/u$,
introducing $L_m=\ln^mB-\ln^mA$, one finds
\begin{equation}\label{eq:Fa_exp}
 \mathcal F_a
 =L_1+\frac{a\epsilon}{2}L_2
   +a^2\epsilon^2\left(\frac{L_3}{6}
                  +\frac{\zeta_2}{2}L_1\right)
   +\mathcal O(\epsilon^3).
\end{equation}
Thus $\mathcal F_4-\mathcal F_6=-\epsilon L_2
+\mathcal O(\epsilon^2)$. Assuming Eq.~\eqref{eq:local-pole-cancellation-criterion} and writing
$\mathcal U_\epsilon=\mathcal U_{-1}/\epsilon+
\mathcal O(\epsilon^0)$, the finite limit is
\begin{equation}
 \Delta\tilde s^{(3,V)}
 +\sum_{\{ij\}}\Delta \tilde s_{\{ij\}}^{(3,c.t.,1)}
 =\int\rmd\Phi_{\rm red}\,
   \left[\mathcal H_0\ln\frac BA
       -\mathcal U_{-1}\left(\ln^2B-\ln^2A\right)\right].
 \label{eq:finite-counterterm-virtual}
\end{equation}
In the convention of Eq.~\eqref{eq:coupling-counterterm-kernel}, the
second term equals $2\beta_0\mathcal B_0(\ln^2B-\ln^2A)$.
This is the finite remainder associated with the different energy
scaling of the ultraviolet counterterm. It must be retained even when
all infrared poles of $\mathcal H_\epsilon$ cancel locally.

For $0$-Jettiness, the remaining integration over $\rho$ can be performed
analytically. Since the reduced kernels do not depend on this variable,
all its dependence in Eq.~\eqref{eq:finite-counterterm-virtual} is
contained in the logarithmic moments
\begin{equation}
 J_m(x,w)=\int_0^\infty\frac{\rmd\rho}{\rho}
       \left[\ln^m B_0(\rho;x,w)-\ln^m A_0(\rho;x,w)\right],
 \qquad m=1,2,
 \label{eq:rho-logarithmic-moments}
\end{equation}
where $A_0$ and $B_0$ are the measurements in
Eq.~\eqref{eq:reduced-measurements} evaluated for $0$-Jettiness.
The two individual emissions change hemisphere at $\rho=1$ and
$\rho=\eta/\zeta$, while their sum changes hemisphere at
$\rho=(1+\eta)/(1+\zeta)$. Outside the interval bounded by the first
two values, $A_0=B_0$ and the integrand vanishes. Splitting the remaining
interval at the third value gives the analytic expressions reported in
Appendix~\ref{app:rho-integral}. The finite result is therefore obtained
by replacing $\ln(B/A)$ and $\ln^2B-\ln^2A$ in
Eq.~\eqref{eq:finite-counterterm-virtual} by $J_1$ and $J_2$,
respectively, and omitting the $\rho$ integration. In particular, the
second moment must be retained because of the UV scaling mismatch.

\subsection{Extension to generic $N$-Jettiness}
\label{sec:n-jettiness-extension}

For $0$-Jettiness the two beam directions are the only hard directions
entering the squared matrix element and the measurement function. With additional hard
partons, the eikonal for a given dipole $\{a,b\}$ still involves only
two hard directions, $n_a$ and $n_b$. We write the dipole contribution as
\begin{equation}
 \Delta\tilde{\boldsymbol s}^{(n),\,\text{dip.}}_{\TauN}
 =\sum_{a\ne b}\boldsymbol T_a\cdot\boldsymbol T_b\,
                 \Delta\tilde s^{(n)}_{\{a,b\}},
 \label{eq:dipoledef}
\end{equation}
where $a,b$ label hard partons and $\{ij\}$ continues, as in the previous section, to denote a pair
of emitted partons in the subtraction. The measurement function
\begin{equation}
 \TauN(p_1,\ldots,p_m)=\sum_{r=1}^{m}\min_c\{n_c\cdot p_r\}.
 \label{eq:njettiness-weighted-measurement}
\end{equation}
depends on the momenta of all hard partons $n_c=(1,\vec n_c)$, with $\vec n_c^2 = 1$.

Through three loops, the dipole part of the squared soft current is
invariant under crossing, so the same kernel enters Eq.~\eqref{eq:dipoledef}
for initial--initial, initial--final and final--final pairs~\cite{Zhu:2020ftr}.
We can therefore use the phase space of Sec.~\ref{subsec:deltaSR} for
any dipole by boosting to the rest frame of $n_a+n_b$ and aligning the
transformed $n_a$ with the positive $z$ axis. 
For both beam and jet directions we use future-directed lightlike
vectors with $n_c^0=1$. For two distinct directions their sum is timelike,
since $(n_a+n_b)^2=2n_a\cdot n_b=2(1-\vec n_a\cdot\vec n_b)>0$.
The combined transformation $\Lambda_{ab}$ gives
\begin{equation}
 \Lambda_{ab}n_a=\kappa_{ab}n,\qquad
 \Lambda_{ab}n_b=\kappa_{ab}\bar n,\qquad
 \kappa_{ab}=\sqrt{\frac{n_a\cdot n_b}{2}}.
 \label{eq:dipole-frame-transformation}
\end{equation}
The eikonal is invariant under the rescaling of either of its reference
vectors, so we evaluate it with $n$ and $\bar n$ as before. In the
measurement functions each $n_c^{(ab)}=\Lambda_{ab}n_c$ keeps its boosted
normalization, so that $n_c^{(ab)}\cdot(\Lambda_{ab}p)=n_c\cdot p$.
In particular, the two dipole directions enter the minimum as
$\kappa_{ab}n$ and $\kappa_{ab}\bar n$.

In this frame we project the parent $P_{ij}$ according to Eq.~\eqref{eq:Pbar}.
Both measurements in $\mathcal W_1$ of Eq.~\eqref{eq:measurement-split}
then depend only on the spectator $q_1=p_k$ and the projected parent
$q_2=\bar P_{ij}$. The integration over the splitting variables therefore
gives the same kernels $\mathcal I_{\{ij\},\epsilon}(x,w,\phi)$ as for
$0$-Jettiness. The second term, $\mathcal W_2$, can now contribute
because a hard direction outside the dipole can distinguish $P_{ij}$
from $\bar P_{ij}$ through its transverse component. The projection
changes the parent's transverse magnitude by
$\bar K_t-K_t=P_{ij}^2/(\sqrt{\alpha\beta}+K_t)$. The two inclusive
measurements thus coincide as $P_{ij}^2\to0$ at fixed nonzero
$\alpha\beta$. After integration over
the common energy scale, we add this finite term to the subtracted real
contribution of Eq.~\eqref{eq:rrr-sub} with weight
\begin{equation}
 \ln\frac{\TauN(\hat P+\hat p_k)}{\TauN(\hat{\bar P}+\hat p_k)}.
\end{equation}

We combine the integrated $\mathcal W_1$ term with the virtual
contribution as in Sec.~\ref{sec:virt}. Within a given partonic and
colour channel, the splitting, virtual and coupling-renormalization
kernels give the same $\mathcal H_\epsilon$ as for $0$-Jettiness. The
condition for its poles to cancel at fixed reduced kinematics,
Eq.~\eqref{eq:local-pole-cancellation-criterion}, therefore applies to
each hard geometry.

Although hard direction are fixed four-vectors, if we want to use the 
the parametrization of soft partons as in  Eq.~\eqref{eq:moms-Q}, we need to rotate
away the 
$d$-dimensional components of one of the 
unresolved partons. Such rotation introduces    $(d-4)$-dimensional components to  
four-vectors of hard emitters, leading to additional complications for generic $N$-Jettiness case. 
These extra-dimensional components enter the $N$-Jettiness measurement through
the scalar products of the reduced soft momenta with the hard directions.
In our main formula, Eq.~\eqref{eq:combined-counterterm-virtual}, this dependence is
contained entirely in the functions
$\mathcal F_4$ and $\mathcal F_6$.
Since these functions multiply particular combinations of  the integrated counterterms and virtual contribution,
they can be safely evaluated in four dimensions at each point
in the reduced phase space.

Indeed, in the first term of Eq.~\eqref{eq:combined-counterterm-virtual},
$\mathcal F_6$ multiplies the kernel $\mathcal H_\epsilon$, whose poles
cancel at fixed reduced kinematics after integration over the splitting
variables.\footnote{The splitting integration itself requires the full
$d$-dimensional kinematics. For example, in Eq.~\eqref{eq:moms-Q} the
$y$ component of the splitting momentum is $Q_t\sin\theta\cos\xi$. The
integration over $\xi$ is already included in
$\mathcal I_{\{ij\},\epsilon}$.} The finite contribution therefore
requires only the leading term of $\mathcal F_6$, namely $L_1=\ln(B/A)$,
whose angular average can be taken in four dimensions.

In the second term of Eq.~\eqref{eq:combined-counterterm-virtual}, the simple UV pole of $\mathcal U_\epsilon$ requires
the difference $\mathcal F_4-\mathcal F_6$ through order $\epsilon$.
The two weights have the same leading term $L_1$ at every orientation of
the reduced momenta. It therefore cancels before angular averaging,
together with any ${\cal O}(\epsilon)$ corrections to its average. At the
canonical scale $\mu=e^{-\gamma_E}/u$, Eq.~\eqref{eq:Fa_exp} gives
$\mathcal F_4-\mathcal F_6=-\epsilon L_2+\mathcal O(\epsilon^2)$, where
$L_2=\ln^2 B-\ln^2 A$. The explicit factor of $\epsilon$ cancels the UV
pole, so only the four-dimensional angular average of $L_2$ enters the
finite remainder.

For the two beams, the integration over rotations about the dipole
axis supplied a factor $2\pi$. With additional hard directions the
measurement can resolve this azimuth, $\psi$. We keep the soft momenta
in the coordinates of Eq.~\eqref{eq:common-reduced-momenta} and rotate
all the hard directions together, $n_c^{(ab)}(\psi)=R_z(\psi)n_c^{(ab)}$.
Since the kernels already include the factor $2\pi$, the angular
average has measure $\rmd\psi/(2\pi)$. The range $0\leq\phi\leq\pi$
used above also folds together two configurations related by a
reflection in the transverse plane. We denote by $\hat q_1^{(s)}$ the
momentum obtained by replacing $\sin\phi$ by $s\sin\phi$ in $\hat q_1$,
with $s=\pm1$. The transverse component of $\hat q_2$ lies along
$n_x$ in both configurations. The two signs have equal weight. For the
subtracted real term and $\mathcal W_2$, the reflection acts on all
three emission momenta. If the hard geometry has a transverse
reflection symmetry, the two signs give the same result after the
$\psi$ integration.

At each orientation we evaluate the two measurements of
Eq.~\eqref{eq:reduced-measurements} by taking the minimum for each
emission separately and for their sum,
\begin{align}
 A_N^{(s)}&=\min_c\{n_c^{(ab)}(\psi)\cdot\hat q_1^{(s)}\}
            +\min_c\{n_c^{(ab)}(\psi)\cdot\hat q_2\},\notag\\
 B_N^{(s)}&=\min_c\{n_c^{(ab)}(\psi)\cdot(\hat q_1^{(s)}+\hat q_2)\}.
 \label{eq:njettiness-reduced-measurements}
\end{align}
The rapidity moments of Eq.~\eqref{eq:rho-logarithmic-moments} now read
\begin{equation}
 \mathcal J_m^{(ab)}(x,w,\phi)
 =\int_0^\infty\frac{\rmd\rho}{\rho}
   \int_0^{2\pi}\frac{\rmd\psi}{2\pi}\,
   \frac12\sum_{s=\pm1}
   \left[\ln^m B_N^{(s)}-\ln^m A_N^{(s)}\right],
 \qquad m=1,2.
 \label{eq:njettiness-geometry-moments}
\end{equation}
As for $0$-Jettiness, the logarithmic weights vanish wherever both
emissions select the same direction, including in the two rapidity
tails at fixed non-degenerate kinematics. For given $x,w,\phi,\psi,s$,
each projection is a linear combination of $\sqrt\rho$, $1/\sqrt\rho$
and a constant. Equating two projections therefore gives at most a
quadratic equation in $\sqrt\rho$. Between successive positive roots
the minimizing directions are fixed, and the remaining one-dimensional
integral can be evaluated numerically as discussed in
Appendix~\ref{app:rho-integral}.

With the dipole colour factor extracted as in Eq.~\eqref{eq:dipoledef},
the virtual contribution and the integrated $\mathcal W_1$ term at
the canonical scale thus sum to
\begin{equation}
 \int_0^1\rmd x\int_0^1\rmd w\int_0^\pi\rmd\phi\,
 \left[\mathcal H_0\,\mathcal J_1^{(ab)}
       -\mathcal U_{-1}\,\mathcal J_2^{(ab)}\right],
 \label{eq:finite-generic-dipole}
\end{equation}
with $-\mathcal U_{-1}=2\beta_0\mathcal B_0$. At a general scale the
second moment in this expression becomes
$\mathcal J_2^{(ab)}+2\ln(\mu u e^{\gamma_E})\mathcal J_1^{(ab)}$.
For two back-to-back beam directions alone, $\kappa_{ab}=1$, the
measurement is independent of $\psi$ and $s$, and
$\mathcal J_m^{(ab)}(x,w,\phi)$ reduces to $J_m(x,w)$ of
Eq.~\eqref{eq:rho-logarithmic-moments}.

\section{Calculation of $\Delta \tilde{s}^{(3)}$: matrix-element-based infrared subtraction }
\label{sec:ME-based-sub}

It is also possible to address the calculation of the dipole contribution by using a matrix-element-based subtraction along the lines of Ref.~\cite{Frixione:1995ms}. The advantage of this approach is that we achieve the cancellation of singularities in an observable-independent way.
For this reason, in the following we will give formulas for the generic $N$-Jettiness case.

We split the dipole coefficient $\Delta\tilde s^{(n)}_{\{a,b\}}(u)$
defined in Eq.~\eqref{eq:dipoledef} into its individual colour contributions and write 
\begin{align}
 \Delta\tilde s^{(3)}_{\{a,b\}}(u)
 =\sum_X X\,\Delta\tilde s^{(3)}_{X,\{a,b\}}(u) \,,
\end{align}
where $X$ runs over $C_A^2$, $C_F T_F n_f$, $C_A T_F n_f$ and $(T_F n_f)^2$. In what follows, we will explain the subtraction procedure for the gluonic contribution. We give final formulas for all terms at the end of the section.

\subsection{The real-real-virtual and the renormalization contribution}
\label{sec5.1}

We start with the discussion of the 
non-iterative part of 
the real-real-virtual (RRV) contribution, focusing  on its  
dipole-correlated  part. It is obtained by computing the interference of the  one-loop two-gluon current with the Born current,  removing the iterated piece from  the interference 
and dropping all color structures beyond dipoles.
Writing $p_r=E_r n_r$ with $n_r = (1, \vec n_r)$, $r=1,2$ we obtain in Laplace space
\be
\begin{split}
 \Delta \tilde s^{(3,V)}_{C_A^2,\{a,b\}}(u)
 &= \frac{16\,\mu^{6\ep}c_G}{2!}
 \int \prod_{r=1}^2 \bigl(E_r^{1-2\ep}\,\rmd E_r\,[\rmd\Omega_r]\bigr)\,
 W^{(2)}_{V,\{a,b\}}(p_1,p_2)
 \\
 &\quad \times\left(e^{-u\TauN(p_1,p_2)}-e^{-u\TauN(p_{12})}\right) \,.
\end{split}
\label{eq4.2}
\ee
Here, we use $[{\rm d}p_r]=\Omega^{(d-2)}E_r^{1-2\ep}{\rm d}E_r[{\rm d}\Omega_r]/(2\pi)^{d-1}$ with normalization $[{\rm d}\Omega_r]={\rm d}\Omega_r/(4\pi)$ at $d=4$, $p_{12} = p_1 + p_2$, and 
\be
 c_G=\frac{N_{-1}}{N_2},\qquad 
 N_m=e^{-m\gamma_E\ep}\Gamma(1-m\ep).
\label{eq:mes-normalizations}
\ee
Using the symmetry of the $N$-Jettiness measurement functions and the  virtual correction $W_{V,\{a,b\}}^{(2)}$ with respect to the 
permutations of two gluons, we order their energies $E_2 < E_1$  and write  
$E_2 = f E_1$.  The function $W_{V,\{a,b\}}^{(2)}$ is uniform in $E_1$
\be
W_{V,\{a,b\}}^{(2)}
 ( E_1 n_1, E_1 f n_2) = E_1^{-4-2\ep} \; 
W_{V,\{a,b\}}^{(2)}
(  n_1,  f n_2) \,,
\ee
and the the $N$-Jettiness measurement functions are linear in it. Hence, the integration over $E_1$ can be performed, yielding
\be
\begin{split}
 \Delta \tilde s^{(3,V)}_{C_A^2,\{a,b\}}(u)
 &= -\frac{8}{3\ep}(\mu\bar u)^{6\ep}c_G N_6
 \int[{\rm d}\Omega_{12}]\int_0^1{\rm d}f\, f^{1-2\ep}
 W^{(2)}_{V,\{a,b\}}(n_1,fn_2)\,\Delta T_6(n_1,fn_2),
\end{split}
\label{eqe10a}
\ee
with angular measure
\be
[\rmd\Omega_{1\ldots m}]
 = \prod_{r=1}^{m}[\rmd\Omega_r]
 = \prod_{r=1}^{m}\frac{\rmd\Omega_r}{2\Omega^{(d-2)}}\,,
\label{eq:mes-angular-measure}
\ee
the re-scaled Laplace-space variable $\bar u=u e^{\gamma_E}$, and the difference between the $N$-Jettiness measurement function and its inclusive variant,
\be
\label{eq4.6a}
\Delta T_m(p_1,\ldots,p_M)
 =\TauN(p_1,\ldots,p_M)^{m\ep}
 -\TauN\!\left(\sum_{r=1}^M p_r\right)^{m\ep}.
\ee
The function $W^{(2)}_{V,\{a,b\}}$  in  Eq.~(\ref{eqe10a}) contains $1/\ep$ poles; they read
\begin{align}
  \label{eq:RRVdipDiv-nonit}
  & 
  W_{V,\{a,b\}}^{(2)}(p_1,p_2)
 = s_{12}^{-\ep} 
 \Bigg [ \left( \frac{2}{\ep^2} + \frac{1}{2\ep} \log{
 \frac{s_{12}^2 s_{ab}^2}{s_{1a} s_{1b} s_{2a} s_{2b}}}
 \right )
 w^{(2)}_{ab}(p_1,p_2)\nonumber\\
    & - \frac{1}{4\ep} w^{(1)}_{ab}(p_1) w^{(1)}_{ab}(p_2)\left(
\log{
 \frac{s_{12}^2 s_{ab}^2}{s_{1a} s_{1b} s_{2a} s_{2b}}}
- 4 w^R_{ab}(p_1,p_2)     \log{\frac{s_{1b}  s_{2a}}{s_{1a} \, s_{2b}}}
    \right) 
    \Bigg ]+ {\cal O}(\ep^0) \,,
\end{align}
with $s_{12}=2p_1\cdot p_2$, $s_{rc}=2p_r\cdot n_c$ for $r=1,2$ and $c=a,b$, and $s_{ab}=2n_a\cdot n_b$. The functions $w^{(n)}_{ab}$, $n=1,2$ in Eq.~(\ref{eq:RRVdipDiv-nonit}) are non-iterative contributions to single- and double-real eikonal functions~\cite{Catani:2019nqv}. We note that these functions retain full  dependence on the regularization parameter $\ep$.
The function $w^{R}_{ab}(p_1,p_2)$ in Eq.~(\ref{eq:RRVdipDiv-nonit}) reads
\begin{align}
  \label{eq:w2Rdef}
  w^{R}_{ab}(p_1, p_2) & =
  \frac{(p_1 \cdot n_b \, p_2\cdot n_a - p_1 \cdot n_a \, p_2\cdot n_b)}{8 \, p_{12}\cdot n_a\, p_{12}\cdot n_b}\Biggl[
  \nonumber\\
& \qquad 1 +
 \frac{ p_1 \cdot n_a (2 \, p_1\cdot n_b  +  p_2\cdot n_b) + p_2 \cdot n_a (2 \, p_2 \cdot n_b + p_1 \cdot n_b) }{p_1\cdot p_2 \, n_a \cdot n_b}
\Biggr].
\end{align}
Using the  momentum parametrization adopted in Eq.~(\ref{eqe10a}), we obtain 
\begin{align}
\label{eqn:eq:RRVdipDiv-nonit-extracted}
& W_{V,\{a,b\}}^{(2)}(n_1, f n_2 )
= \frac{2}{\ep^2} \left ( 1- \ep \ln (2 f)  \right ) w_{ab}^{(2)} \nonumber
\\
& + \frac{1}{2\ep} 
\left ( 2 w^{(2)}_{ab}- w_{ab}^{(1)}(n_1) w_{ab}^{(1)}(f n_2) 
\right )\ln \rho_{ab}
-\frac{1}{2\ep} \left ( 2 w^{(2)}_{ab} +  w_{ab}^{(1)}(n_1) w_{ab}^{(1)}(f n_2) 
\right )\ln \rho_{12} \nonumber
\\
& -\frac{1}{4\ep} 
\left ( 2 w_{ab}^{(2)} - w_{ab}^{(1)}(n_1) w_{ab}^{(1)}(f n_2) 
\left ( 1 - 4 w_{ab}^{R}
\right ) \right ) \ln \left ( \rho_{1a} \rho_{2b} \right ) \nonumber
\\
& -\frac{1}{4\ep} 
\left ( 2 w_{ab}^{(2)}- w_{ab}^{(1)}(n_1) w_{ab}^{(1)}(f n_2) 
\left ( 1 + 4 w_{ab}^{R} 
\right ) \right ) \ln \left ( \rho_{1b} \rho_{2a} \right )
+W_{V,\{a,b\}}^{(2), \rm fin},
\end{align}
where   $\rho_{ab} = 1 - \vec n_{a} \cdot \vec n_{b}$, the functions $w_{ab}^{(2)}$ and $w_{ab}^{R}$ are evaluated at $p_1 = n_1$ and $p_2 = f n_2$. The last term in Eq.~(\ref{eqn:eq:RRVdipDiv-nonit-extracted}), $W_{V,\{a,b\}}^{(2), \rm fin}$, denotes the finite remnant in the $\ep \to 0$ limit. We extract it from the one-loop current of Ref.~\cite{Czakon:2022dwk} by retaining the full $d$-dimensional tree current in the pole terms before expanding in $\ep$.

The second contribution that we need to consider arises due to the renormalization of the strong coupling constant in the NNLO contribution $\Delta \tilde{s}^{(2)}(u)$. Its $C_A^2$ coefficient reads
\be
\begin{split}
 \Delta \tilde s^{(3,\mathrm{ren})}_{C_A^2,\{a,b\}}(u)
 &= -\frac{44}{3\ep^2}(\mu\bar u)^{4\ep}\frac{N_4}{N_1^2}
 \int[{\rm d}\Omega_{12}]\int_0^1 {\rm d}\xi\,\xi^{1-2\ep}\,
 w^{(2)}_{ab}(n_1,\xi n_2)\,\Delta T_4(n_1,\xi n_2) \,.
\end{split}
\ee

\subsection{The triple-real contribution}

The  triple-real contribution for the three-gluon final state reads 
\be
\begin{split}
 \Delta s^{(3,R)}_{C_A^2,\{a,b\}}(\ell)
 &= -\frac{16\,\mu^{6\ep}}{3\,N_1^3}
 \int\prod_{r=1}^3\bigl(E_r^{1-2\ep}\,\rmd E_r\,[\rmd\Omega_r]\bigr)\,
 w^{(3)}_{ab}(p_1,p_2,p_3)
 \\
 &\quad \times\left[\delta\!\left(\ell-\TauN(p_1,p_2,p_3)\right)
 -\delta\!\left(\ell-\TauN(p_{123})\right)\right],
 \end{split}
\label{eqe7}
\ee
where we have used $p_r = E_r n_r$, $r=1,2,3$ and $p_{123} = p_1 + p_2+p_3$ and $w^{(3)}_{ab}(p_1,p_2,p_3)$ is taken from Ref.~\cite{Catani:2019nqv}.

To proceed further, we order gluons in energy 
\be
\{ E_1,E_2,E_3 \} = E_1 \{  1, \xi,  \xi \eta \} \,,
\label{eqe8}
\ee
with $\xi,\eta \in [0,1]$, and use the symmetry  of the squared 
matrix element and the $N$-Jettiness measurement function to account for all six energy orderings. Expressed in these variables, the phase-space measure
reads
\be
\prod_{r=1}^3\bigl(E_r^{1-2\ep}\,\rmd E_r\,[\rmd\Omega_r]\bigr) =
[ {\rm d} \Omega_{123} ] \; 
{\rm d} E_1 \; E_1^{5-6\ep} \;
{\rm d} \xi \; \xi^{3-4\ep} \;
{\rm d} \eta\; \eta^{1-2\ep} \,.
\label{eq5.2}
\ee
Squared matrix element and $N$-Jettiness measurement functions scale as $E_1^{-6}$ and $E_1$, respectively. We use this information to integrate over $E_1$; switching to Laplace space we find
\be
\Delta \tilde s^{(3,R)}_{C_A^2,\{a,b\}}(u)
 = \frac{16}{3\ep}(\mu\bar u)^{6\ep}
 \frac{N_6}{N_1^3}\,F_{ab} \,,
\ee
where
\be
F_{ab} = 
\int  [ {\rm d} \Omega_{123} ]
\int \limits_{0}^{1} \; 
{\rm d} \xi \; {\rm d} \eta \; \xi^{3-4\ep} \;
 \eta^{1-2\ep} \;
J_{ab} (n_1,\xi n_2, \xi \eta n_3)
\equiv \Big \langle  J_{ab} (n_1,\xi n_2, \xi \eta n_3)
\Big \rangle,
\label{eqe31}
\ee
and 
\be
J_{ab}(p_1,p_2,p_3) = w_{ab}^{(3)}(p_1,p_2,p_3)\; 
\Delta T_6(p_1,p_2,p_3) \,.
\ee

The integral in Eq.~(\ref{eqe31}) contains soft and collinear divergences that need to be regulated. The soft divergence arises in the $\eta \to 0$ limit. We note that, while the function $w^{(3)}_{ab}$ also develops a double-soft divergence for $\xi\to 0$, $\xi^3 J_{ab}$ in Eq.~(\ref{eqe31}) remains integrable in this limit because the difference $\Delta T_6$ sufficiently suppresses the divergence.  

To isolate the $\eta \to 0$ singularity, we write 
\be
F_{ab} = 
\Big  \langle S_\eta 
J_{ab}(\tilde{p}_1, \tilde{p}_2, \tilde{p}_3)
\Big \rangle 
+ \Big \langle \bar S_\eta J_{ab}( \tilde{p}_1, \tilde{p}_2, \tilde{p}_3)
\Big \rangle 
= F_{ab,\eta} + \bar F_{ab,\eta}, 
\label{eqn:Fab-regulated}
\ee
where 
\be
\tilde{p}_1 = n_1,\;\;\; \tilde{p}_2 = \xi n_2, \;\;\;  \tilde{p}_3 = \xi \eta n_3.
\ee
Furthermore, in Eq.~(\ref{eqn:Fab-regulated}) we have defined $\bar S_\eta = 1 - S_\eta$ 
where $S_\eta$ denotes an operator that
extracts the leading $\eta \to 0$
singularity from all functions that 
appear to the right of it. 

As we will explain shortly, 
the first term on the right hand side of  
Eq.~(\ref{eqn:Fab-regulated}) is sufficiently simple and 
can be computed right away.  The second, soft-subtracted term, still contains collinear singularities that need to be removed. To isolate them, we introduce a partition of unity 
\be
1= \theta^{(12)} + \theta^{(13)} + \theta^{(23)},
\ee
where the functions $\theta^{(mn)}$ need to be constructed in such a way that they only allow for collinear $m || n$ singularities while regulating all the other ones. We will use 
\be
\theta^{(12)} = \frac{\rho_{23} \rho_{13}}{d_{123}},
\;\;\;
\theta^{(13)} = \frac{\rho_{12} \rho_{23}}{d_{123}},
\;\;\;
\theta^{(23)} = \frac{\rho_{12} \rho_{13}}{d_{123}},
\label{eq:mes-ggg-sector-weights}
\ee
 with 
\be
d_{123} = \rho_{12} \rho_{13} + \rho_{12} \rho_{23} + \rho_{13} \rho_{23},
\ee
but other choices are possible. 
We then write 
\be
\bar F_{ab,\eta} 
= \bar F_{ab,\eta}^{(12)} + \bar F_{ab,\eta}^{(13)} + \bar F_{ab,\eta}^{(23)},
\ee
where each of the three terms 
is defined as follows 
\be
\bar F_{ab,\eta}^{(mn)} = 
\Big  \langle 
\bar S_\eta  \; \theta^{mn} J_{ab}(\tilde{p}_1, \tilde{p}_2, \tilde{p}_3)
\Big \rangle.
\label{eq:local-sector}
\ee
We modify the above equation 
by inserting the identity operator 
\be
\iden = C_{mn} + \bar C_{mn},
\ee
into the integrand in Eq.~(\ref{eq:local-sector}).
Here $\bar C_{mn} = \iden - C_{mn}$ and 
$C_{mn}$ is the collinear subtraction operator. 
For the discussion of  integrated subtracted terms,  we need the spin-averaged version of this limit,\footnote{We note that the exact limit that includes spin 
correlations is discussed in Appendix~\ref{appc}.} which reads
\be
\label{eqn:J_ab-doublecol-spin-averaged}
\langle C_{mn} \; \theta^{mn} J_{ab}(\tilde{p}_1, \tilde{p}_2, \tilde{p}_3)\rangle_\phi
= \frac{2}{(\tilde{p}_m \cdot \tilde{p}_n)}
P\left (\frac{E_m}{E_m+E_n}
\right ) w^{(2)}_{ab}(\tilde{p}_{mn},\tilde{p}_r) \;
\Delta T_6(\tilde{p}_{mn},\tilde{p}_r),
\ee
where $E_{m,n}$ are the energy components 
of the four-vectors $\tilde{p}_{m,n}$ respectively.
Furthermore, in the above equation $r \ne m,n$, and the momentum
$\tilde{p}_{mn}$ is carried by partons that are clustered together 
$\tilde{p}_{mn} = (E_m + E_n)(1, \vec n_m)$. The spin-averaged splitting function for $g^* \to gg$ on the right hand side of Eq.~(\ref{eqn:J_ab-doublecol-spin-averaged}) reads
\be
P(z) = \frac{z}{1-z}+\frac{1-z}{z} + z(1-z).
\ee

Finally, we write the contribution as 
\be
F_{ab} = F_{ab,\eta} + \sum \limits_{(mn)} \bar F_{ab,\eta}^{(mn)}
= F_{ab,\eta} + \sum \limits_{(mn)} C\bar F_{ab,\eta}^{(mn)}
+  \sum \limits_{(mn)} 
{\cal R} \bar F_{ab,\eta}^{(mn)},
\label{eqn:F_ab-final}
\ee
where 
\be
\begin{split}
& C \bar F_{ab,\eta}^{(mn)} = 
\Big \langle 
\bar S_\eta  \; C_{mn}  \; \theta^{(mn)} \; J_{ab}(\tilde{p}_1, \tilde{p}_2, \tilde{p}_3) \Big \rangle_\phi ,
\\
& {\cal R} \bar F_{ab,\eta}^{(mn)} = 
\Big  \langle 
\bar S_\eta  \; \bar C_{mn}  \; \theta^{(mn)} J_{ab}(\tilde{p}_1, \tilde{p}_2, \tilde{p}_3) \Big  \rangle .
\end{split}
\ee
The first two terms on the right hand side of Eq.~(\ref{eqn:F_ab-final}) 
contain divergences, which we discuss below. The last term is fully regulated\footnote{We note that, in practice, we need to average this term in each sector $(mn)$ over four azimuths $\phi+j\pi/2$, $j=0,1,2,3$, of parton $n$ about $\vec n_m$ while keeping all other variables fixed to cancel remaining divergent azimuth-dependent contributions.} and can be computed numerically in four dimensions by means of Monte Carlo integration.

\subsubsection{The soft contribution}
We begin by computing  the soft limit described by the function $F_{ab,\eta}$.  Introducing  four vectors $q_1 = \tilde{p}_1, q_2= \tilde{p}_2, q_a=n_a,\ q_b=n_b$, we write
the soft limit of the eikonal function as 
\be
S_\eta \; w_{ab}^{(3)}(\tilde{p}_1, \tilde{p}_2, \tilde{p}_3) 
 = \sum \limits_{(mn)} 
a_{mn} \frac{2 q_m q_n}{(q_m \tilde{p}_3) (q_n \tilde{p}_3)}\,,
\ee
where here, and in the following, we sum over $(mn)\in\{(ab),(12),(a1),(a2),(b1),(b2)\}$. The coefficients $a_{mn}$ are $\tilde{p}_3$-independent functions 
of $\tilde{p}_1, \tilde{p}_2,n_a,n_b$ which we compute by considering  the $\tilde{p}_3 \to 0$
limit of the triple-real 
contribution $w_{ab}^{(3)}(p_1,p_2,p_3)$. We obtain 
\begin{align}
  \label{eq:w3forE1llE2E3}
 & a_{ab} = 
 \frac{1}{4} \left(w^{(1)}_{ab}(p_1) \;  w^{(1)}_{ab}( p_2) - 2 w^{(2)}_{ab}( p_1, p_2)\right),
 \nonumber\\
  & a_{12} =  \frac{1}{4} \left(w^{(1)}_{ab}(p_1) w^{(1)}_{ab}(p_2) + 2 w^{(2)}_{ab} (p_1, p_2)\right),
  \nonumber\\
   & a_{a1}= -  \frac{1}{8} \left(w^{(1)}_{ab}(p_1) w^{(1)}_{ab}(p_2) (1 - 4 w^{R}_{ab}(p_1, p_2)) - 2 w^{(2)}_{ab}(p_1, p_2)\right),
   \nonumber\\
   & a_{b2} =  -  \frac{1}{8} \left(w^{(1)}_{ab}(p_1) w^{(1)}_{ab}(p_2) (1 - 4 w^{R}_{ab}(p_1, p_2)) - 2 w^{(2)}_{ab}(p_1, p_2)\right),
   \nonumber\\
  &  a_{b1} =  -  \frac{1}{8} \left(w^{(1)}_{ab} (p_1) w^{(1)}_{ab}(p_2) (1 + 4 w^{R}_{ab}(p_1, p_2)) - 2 w^{(2)}_{ab} (p_1, p_2)\right),
  \nonumber\\
 & a_{a2} =  -  \frac{1}{8}  \left(w^{(1)}_{ab}(p_1) w^{(1)}_{ab}(p_2)(1 + 4 w^{R}_{ab}(p_1, p_2)) - 2 w^{(2)}_{ab}(p_1, p_2)\right).
 \end{align}
It is straightforward to integrate over directions and the energy parameter of the gluon with momentum $\tilde{p}_3$.  Using 
\be
\int [ {\rm d} \Omega_3 ] \; 
\int_0^1 {\rm d} \eta \; \eta^{1-2\ep}
\frac{2 q_m q_n}{(q_m \tilde{p}_3 ) (q_n \tilde{p}_3 ) }
= \frac{2^{-2\ep}}{\ep^2 \xi^2}  \;
\frac{\Gamma^2(1-\ep)}{\Gamma(1-2\ep)} 
\; \eta_{mn}^{-\ep} \; 
F_{21}(-\ep,-\ep,1-\ep,1-\eta_{mn}) \,,
\ee
with $\eta_{mn} = \rho_{mn}/2$, the function $F_{ab,\eta}$ becomes 
\begin{align}
F_{ab,\eta} ={} & \frac{\Gamma^2(1-\ep) 2^{-\ep}}{\ep^2 \Gamma(1-2\ep)} \; 
\int [ {\rm d} \Omega_{12} ] \int_0^1 {\rm d} \xi \; \xi^{1-4\ep} \nonumber \\
& ~~~~~ \times
\Delta T_6(n_1,\xi n_2)  
\sum \limits_{ mn}
a_{mn} \rho_{mn}^{-\ep} 
F_{21}\left ( -\ep,-\ep,1-\ep,1-\eta_{mn} 
\right ) \,.
\end{align}
To conform with the notation used when computing the  double-real virtual  contribution, 
we rename $\xi \to f$
and write the above equation as follows
\be
F_{ab,\eta} =  
\; \sum \limits_{ (mn) }
\int [ {\rm d} \Omega_{12} ] \; 
\int 
{\rm d} f \; f^{1-2\ep} \;
a_{mn}(n_1,f n_2) \;  \Delta T_6 (n_1,f n_2) \; 
g_{\rm soft}(f,\rho_{mn}),
\label{eqe19}
\ee
where 
\be
g_{\rm soft} = 
\frac{(2 f^2 \rho_{mn})^{-\ep} }{\ep^2 }
+ {\rm Li}_2\left (1- \frac{\rho_{mn}}{2}  \right )
- \frac{\pi^2}{6} +{\cal O}(\ep).
\ee

\subsubsection{Collinear contributions} As the next  step, we  compute the sum of three collinear contributions, i.e.~the second term on the right hand side of Eq.~(\ref{eqn:F_ab-final}). We use Eq.~(\ref{eqn:J_ab-doublecol-spin-averaged}) to derive the collinear limits, write $\tilde{p}_m \cdot \tilde{p}_n = E_m E_n \rho_{mn}$ with $\rho_{mn} = 1- \vec n_n \cdot \vec n_m$, 
and integrate  over the angles of the gluon $p_n$ 
using the following equation
\be
\int  \frac{[{\rm d} \Omega_n]}{\rho_{mn}} = -\frac{2^{-2\ep}}{2\ep}
\frac{\Gamma^2(1-\ep)}{\Gamma(1-2\ep)} 
= -\frac{N_\ep}{2\ep}.
\label{eqe25}
\ee
There are three choices of the clustered $(mn)$ gluon pairs that we have to  consider.

\paragraph{Gluons $1$ and $2$
are clustered.}
In this case, $m=1$, $n=2$, and  $r =3$, so that 
\be
E_m = 1,\;\;\; E_n = \xi, \;\;\;
\tilde{p}_{mn} =(1 + \xi )n_1, \;\;\; 
\tilde{p}_3 = \xi \eta n_3,
\;\;\; \tilde{p}_1 \tilde{p}_2 = \xi \rho_{12}.
\ee
Hence,  we require 
\be
\begin{split}
C{\bar F}_{ab,\eta}^{(12)} 
& = \int [{\rm d} \Omega_{123}]
\int {\rm d} \xi\; \xi^{3-4\ep} 
\; {\rm d} \eta \; \eta^{1-2\ep} \; 
\bar S_\eta \; \Bigg [
\frac{2}{(\tilde{p}_1 \tilde{p}_2)} P \left (\frac{1}{1+\xi}   \right )
\\
& \times w_{ab}^{(2)}\left ( (1+\xi) n_1, \eta \xi n_3 \right )
\Delta T_6( (1+\xi) n_1, \eta \xi n_3 ) \Bigg ].
\label{eq5.28}
\end{split}
\ee
We note that the soft-subtraction operator $\bar S_{\eta}$ removes the $\eta \to 0$ non-integrable singularity 
from the term in square brackets.  However, 
for this clustering assignment, the  $\eta \to 0$ limit  is non-singular because   the difference of two $N$-Jettiness functions $\Delta T_6$  vanishes. 
Because of this, the soft-subtraction    operator 
$\bar S_\eta$ in Eq.~(\ref{eq5.28}) 
can be 
replaced with the identity operator.  Then, using  Eq.~(\ref{eqe25}), 
to integrate over  directions of the gluon $2$, 
we obtain 
\be
\begin{split}
C {\bar F}_{ab,\eta}^{(12)} 
& = - \frac{N_\ep}{\ep}
\int [{\rm d} \Omega_{13}]
\int {\rm d} \xi\; \xi^{3-4\ep} 
\; {\rm d} \eta \; \eta^{1-2\ep}
\; \frac{1}{\xi}  P \left (\frac{1}{1+\xi}   \right )
\\
& \times w^{(2)}_{ab}\left ( (1+\xi) n_1, \eta \xi n_3 \right )
\Delta T_6( (1+\xi) n_1, \eta \; \xi n_3 ).
\end{split}
\label{eq5.42}
\ee
Singularities of the above equation  should cancel 
singularities in the RRV-contribution Eq.~(\ref{eqe10a}). However, the phase-space parametrization  there is different from that of 
Eq.~(\ref{eq5.42}). To align them, we keep $\xi$ and introduce
\be
f = \frac{\xi \eta}{1+\xi} \,.
\ee
Using homogeneity of $\Delta T_6$ and 
$w_{ab}^{(2)}$, we  factorize the 
$\xi$-dependence 
\be
\begin{split}
& w_{ab}^{(2)}((1+\xi) n_1, \eta \xi n_3) 
= (1+\xi)^{-4} w_{ab}^{(2)} \left (n_1, f n_3 \right ), 
\\
& \Delta T_6((1+\xi) n_1, \eta \xi n_3) 
=(1+\xi)^{6\ep} \Delta T_6 \left ( n_1, f n_3 \right ), 
\end{split}
\ee
and find 
\be
\begin{split}
C{\bar F}_{ab,\eta}^{(12)} 
& = -\frac{N_\ep}{\ep}
\int [{\rm d} \Omega_{13}]
 \int \limits_{0}^{1} {\rm d} \xi\; \xi^{-2 \ep} (1+\xi)^{-2+4\ep} 
P \left (\frac{1}{1+\xi}   \right )
\\
& 
\times \int \limits_{0}^{\xi/(1+\xi)} 
{\rm d} f \; f^{1-2\ep} \;
w_{ab}^{(2)}\left ( n_1, f n_3 \right )
\Delta T_6( n_1, f n_3 ).
\end{split}
\ee
Changing the order of integration, we obtain  
\be
\begin{split}
C{\bar F}_{ab,\eta}^{(12)} 
& = - \frac{N_\ep}{\ep}
\int [{\rm d} \Omega_{13}]
\int \limits_{0}^{1/2} 
{\rm d} f \; f^{1-2\ep} \;
w_{ab}^{(2)}\left ( n_1, f n_3 \right )
\Delta T_6( n_1, f n_3 )
\\
& 
\times \int \limits_{f/(1-f)}^{1} {\rm d} \xi\; \xi^{-2 \ep} (1+\xi)^{-2+4\ep} 
P \left (\frac{1}{1+\xi}   \right ).
\end{split}
\ee
We observe that the integration over energy fraction $f$ 
in the above equation does not quite match similar integration in the RRV case because the integration over $f$ does not extend beyond the $f = 1/2$ point. As we will see below, this problem disappears when considering the remaining ways to cluster gluons are considered.

\paragraph{Clustering gluons $1$ and $3$.}

 If $m=1$, $n=3$ and  $r=2$, 
then 
\be
E_m = 1,\;\;\; E_n = \xi \eta, \;\;
\tilde{p}_{mn} = (1+\eta \xi) n_1,
\;\;\;
\tilde{p}_2 = \xi n_2, 
\;\; \tilde{p}_1 \tilde{p}_3 = \xi \eta \rho_{13}. 
\ee
Using these formulas and integrating over directions of the gluon $3$, we find 
\be
\begin{split}
C{\bar F}_{ab,\eta}^{(13)} 
& = -\frac{N_\ep}{\ep}
\int [{\rm d} \Omega_{12}]
\int {\rm d} \xi\; \xi^{3-4\ep} 
\; {\rm d} \eta \; \eta^{1-2\ep} \; \bar S_\eta \; 
\frac{1}{\xi \eta}  P \left (\frac{1}{1+\xi \eta}   \right )
\\
& \times w_{ab}^{(2)}\left ( (1+\xi \eta) n_1, \xi n_2 \right )
\; 
\Delta T_6( (1+\xi \eta) n_1,  \; \xi n_2 ).
\label{eqe35}
\end{split}
\ee

To proceed further, we separate contributions 
with and without $\eta \to 0$ subtraction operator,   and write 
\be
C{\bar F}_{ab,\eta}^{(13)} 
= 
C{\bar F}_{ab,\eta}^{(13),a} 
+
C{\bar F}_{ab,\eta}^{(13),b} 
, 
\ee
where the first term is obtained by  setting 
$\bar S_\eta \to 1$ and the second by setting $\bar S_\eta \to -S_\eta$ in Eq.~(\ref{eqe35}).

Starting with $C{\bar F}_{ab,\eta}^{(13),a}  $, we 
change variables to bring this expression in line with the parametrization of the 
RRV contributions  Eq.~(\ref{eqe10a}). Specifically,
we keep $\eta$ and introduce
\be
f = \frac{\xi}{1+\xi \eta}.
\ee
The integration region becomes 
\be
0 < \eta < 1, 
\;\;\;  0 < f < (1+\eta)^{-1}.
\ee
 Changing the order of integration, we obtain
\be
\begin{split}
C{\bar F}_{ab,\eta}^{(13),a} 
& = -\frac{N_\ep}{\ep}
\int [{\rm d} \Omega_{12}]
\int \limits_{0}^{1} {\rm d} f f^{2-4\ep}
w_{ab}^{(2)}\left ( n_1, f n_2 \right )
\Delta T_6( n_1,  \; f n_2 )
\\
& \times  \int \limits_{0}^{1}
 {\rm d} \eta 
\frac{ \eta^{-2\ep}}{(1-\eta f)^{2\ep}} \; P(1-\eta f) \; 
\left ( 
\theta\left(
\frac{1}{2} -f \right ) 
+ \theta\left (f-\frac{1}{2} \right )
\theta\left (
\frac{1-f}{f}-\eta \right )
\right ).
\end{split}
\ee

This quantity has a divergence  at $\eta = 0$ which is hidden
in the splitting function. We expose it by writing 
\be
(1-\eta f)^{-2\ep}
P(1-\eta f) 
= \frac{1}{\eta f} + P_{\rm reg}(\eta f),
\ee
where $P_{\rm reg}(\eta f)$ is regular and can be integrated over $\eta$ and $f$.
We then   write 
\be
C{\bar F}_{ab,\eta}^{(13)a}
= 
C{\bar F}_{ab,\eta}^{(13)a1}
+ 
C{\bar F}_{ab,\eta}^{(13)a2}
,
\ee
where 
\be
\begin{split}
C{\bar F}_{ab,\eta}^{(13)a1}
& = -\frac{N_\ep}{\ep}
\int [{\rm d} \Omega_{12}]
\int \limits_{0}^{1} {\rm d} f f^{1-4\ep}
w_{ab}^{(2)}\left ( n_1, f n_2 \right )
\Delta T_6( n_1,  \; f n_2 )
\\
& \times  \int \limits_{0}^{1}
 {\rm d} \eta  \;
\eta^{-2\ep-1}
\left ( 
\theta\left(
\frac{1}{2} -f \right ) 
+ \theta\left (f-\frac{1}{2} \right )
\theta\left (
\frac{1-f}{f}-\eta \right )
\right ), 
\end{split}
\ee
and 
\be
\begin{split}
C{\bar F}_{ab,\eta}^{(13)a2}
& = -\frac{N_\ep}{\ep}
\int [{\rm d} \Omega_{12}]
\int \limits_{0}^{1} {\rm d} f f^{2-4\ep}
w_{ab}^{(2)}\left ( n_1, f n_2 \right )
\Delta T_6( n_1,  \; f n_2 )
\\
& \times  \int \limits_{0}^{1}
 {\rm d} \eta \;
\eta^{-2\ep} \; P_{\rm reg}(\eta f)
\left ( 
\theta\left(
\frac{1}{2} -f \right ) 
+ \theta\left (f-\frac{1}{2} \right )
\theta\left (
\frac{1-f}{f}-\eta \right )
\right ). 
\end{split}
\ee

The term $C{\bar F}_{ab,\eta}^{(13)a1}$ can be simplified further by integrating over $\eta$. We find 
\be
\int \limits_{0}^{1} 
\frac{{\rm d}\eta}{\eta^{1+2 \ep}
}
\left ( 
\theta\left(
\frac{1}{2} -f \right ) 
+ \theta\left (f-\frac{1}{2} \right )
\theta\left (
\frac{1-f}{f}-\eta \right )
\right )
= -\frac{1}{2\ep} + \frac{1}{2\ep} \theta \left ( f - \frac{1}{2} \right ) 
\left ( 1 - e^{-2\ep L_f} 
\right ),
\ee
where 
\be
L_f = \ln \frac{1-f}{f}.
\ee

The contribution 
$C{\bar F}_{ab,\eta}^{(13)b}$
is obtained by  extracting the   $\eta \to 0$ singularity 
in Eq.~(\ref{eqe35}), 
and integrating over $\eta$. 
We recall that 
$\bar S_\eta$ should be replace with $- S_\eta$ 
in that term, applying the replacement yields
\be
\begin{split}
C{\bar F}_{ab,\eta}^{(13)b}
& = -\frac{N_\ep}{\ep}
\int [{\rm d} \Omega_{12}]
\int {\rm d} \xi\; \xi^{1-4\ep} 
\; \frac{1}{2\ep} \; 
w_{ab}^{(2)}\left (  n_1, \xi n_2 \right )
\Delta T_6(  n_1,  \; \xi n_2 ).
\end{split}
\label{eqe64}
\ee
We rename $\xi \to f$ in the above equation  to conform with the notations used in the RRV contribution, 
put all the different terms together and find
\begin{align}
C{\bar F}_{ab,\eta}^{(13)} 
& = -\frac{N_\ep}{\ep}
\int [{\rm d} \Omega_{12}]
\int \limits_{0}^{1} {\rm d} f f^{2-4\ep}
w_{ab}^{(2)}\left ( n_1, f n_2 \right )
\Delta T_6( n_1,f n_2 )
\Bigg [ 
\theta \left (f-\frac{1}{2} \right ) 
\frac{\left ( 1- e^{-2\ep L_f}
\right )}{2\ep f}
\nonumber 
\\
& +   \int \limits_{0}^{1}
 {\rm d} \eta 
\; \eta^{-2\ep} P_{\rm reg}(\eta f)
\left ( 
\theta\left(
\frac{1}{2} -f \right ) 
+ \theta\left (f-\frac{1}{2} \right )
\theta\left (
\frac{1-f}{f}-\eta \right )
\right )
\Bigg ]. 
    \end{align}

\paragraph{ Clustering  gluons $2$ and 
$3$.}

If $m=2$, $n=3$, then $r=1$ and 
\be
E_m = \xi,\;\;\; E_n = \xi \eta, 
\;\; \tilde{p}_{mn} = \xi(1+\eta) n_2,
\;\; \tilde{p}_1 = n_1,
\;\;\; \tilde{p}_2 \tilde{p}_3 = \xi^2 \eta \rho_{23}.
\ee
Hence, the relevant collinear limit reads  
\be
\begin{split}
C{\bar F}_{ab,\eta}^{(23)} 
& = - \frac{N_\ep}{\ep}
\int [{\rm d} \Omega_{12}]
\int \limits_{0}^{1} 
{\rm d} \xi\; {\rm d} \eta \; \xi^{3-4\ep} 
\;  \eta^{1-2\ep} \bar S_\eta
\Bigg [
\frac{1}{\xi^2 \eta}  P \left (
\frac{1}{1+\eta}   \right )
\\
& \times w_{ab}^{(2)}
\left ( \xi (1+\eta) n_2, n_1 \right )
\Delta T_{6}( n_1,\xi (1+\eta) n_2 )
\Bigg ].
\label{eqe49}
\end{split}
\ee
Following the discussion of the preceeding 
clustering case, we write 
\be
C{\bar F}_{ab,\eta}^{(23)} 
=
C{\bar F}_{ab,\eta}^{(23)a} 
+
C{\bar F}_{ab,\eta}^{(23)b}, 
\ee
where in the first term on the right-hand side  we use   $\bar S_\eta \to 1$ 
and in the second one $\bar S_\eta \to - S_\eta$.
We first consider the ``unsubtracted''
part, and change integration variables from $\xi$ to
\be
f = \xi (1+\eta) \,.
\ee

Then, changing the order of integration, and performing an  additional variable transformation  $f \to 1/f$ to map 
all  integration ranges on  $[0,1]$ intervals, we find 
\be
\begin{split}
C{\bar F}_{ab,\eta}^{(23)a} 
& = -\frac{N_\ep}{\ep}
\int [{\rm d} \Omega_{12}] \Bigg [ \; 
\int \limits_{0}^{1} {\rm d} f \;  f^{1-4\ep}
w_{ab}^{(2)}(n_1,f n_2) \Delta T_{6}(n_1,f n_2)
\int \limits_{0}^{1} {\rm d} \eta \; G(\eta)
\\
& + 
\int \limits_{1/2}^{1} 
{\rm d} f \;  f^{1-2\ep} w_{ab}^{(2)}(n_2,f n_1) \Delta T_{6}(n_2, f n_1)
\int \limits_{(1-f)/f}^{1}
\; {\rm d} \eta \; G(\eta)
\Bigg ],
\end{split}
\label{eqe5.79}
\ee
where 
\be
G(\eta) = \eta^{-2\ep} (1+\eta)^{-2+4\ep} 
P\left ( \frac{1}{1+\eta} \right ).
\ee
The function $G(\eta)$  develops a singularity at $\eta = 0$; given the integration boundaries over $\eta$, this singularity  occurs  in the first term 
on the right-hand side of Eq.~(\ref{eqe5.79}). Writing 
\be
(1+\eta)^{-2+4\ep} P\left ( 
\frac{1}{1+\eta}
\right ) = \frac{1}{\eta} 
+ W_{\rm reg}(\eta), 
\ee
we find 
\be
\begin{split}
C{\bar F}_{ab,\eta}^{(23)a}
& = -\frac{N_\ep}{\ep}
\int [{\rm d} \Omega_{12}] \Bigg [
\int \limits_{0}^{1} {\rm d} f \;  f^{1-4\ep}
w_{ab}^{(2)}(n_1,f n_2) \Delta T_{6}(n_1,f n_2)
\Big [ -\frac{1}{2\ep}
+
\int \limits_{0}^{1} {\rm d} \eta \; \eta^{-2\ep} 
W_{\rm reg}(\eta)
\Big ]
\\
& + 
\int \limits_{1/2}^{1} 
{\rm d} f \;  f^{1-2\ep} w_{ab}^{(2)}(n_2,f n_1) \Delta T_{6}(n_2, f n_1)
\int \limits_{(1-f)/f}^{1}
\; {\rm d} \eta \; G(\eta)
\Bigg ].
\end{split}
\label{eqe40}
\ee

Taking the $\eta \to 0$ limit in Eq.~(\ref{eqe49}),  
and accounting for the fact that we need the 
$-S_\eta$ contribution, we obtain  
\be
C{\bar F}_{ab,\eta}^{(23)b} 
 = -\frac{N_\ep}{\ep}
\int [{\rm d} \Omega_{12}]
\int \limits_{0}^{1} {\rm d} \xi \;  \xi^{1-4\ep}
w_{ab}^{(2)}(n_1,\xi n_2) \Delta T_{6}(n_1,\xi n_2)
 \; \frac{1}{2\ep}.
\ee
Putting the two terms together, we observe the cancellation of soft singularity  and find 
\be
\begin{split}
C{\bar F}_{ab,\eta}^{(23)} 
& = -\frac{N_\ep}{\ep}
\int [{\rm d} \Omega_{12}] \Bigg [
\int \limits_{0}^{1} {\rm d} f \;  f^{1-4\ep}
w_{ab}^{(2)}(n_1,f n_2) \Delta T_{6}(n_1,f n_2)
\int \limits_{0}^{1} {\rm d} \eta \; \eta^{-2\ep} 
W_{\rm reg}(\eta)
\\
& + 
\int \limits_{1/2}^{1} 
{\rm d} f \;  f^{1-2\ep} w_{ab}^{(2)}(n_2,f n_1) \Delta T_{6}(n_2, f n_1)
\int \limits_{(1-f)/f}^{1}
{\rm d}\eta\;G(\eta)
\Bigg ].
\end{split}
\ee
\\

Combining the different collinear contributions and expanding 
in $\ep$, we observe a remarkable simplification of the result, which reads 
\begin{align}
\sum \limits_{(mn)} 
C{\bar F}_{ab,\eta}^{(mn)}
={} &
-\frac{N_\ep}{\ep}
\int [{\rm d} 
\Omega_{12}]
\int \limits_{0}^{1} {\rm d} 
f \; f^{1-2\ep}
\; w_{ab}^{(2)}
(n_1, f n_2) \; \nonumber \\
& ~~~~ \times \Delta T_6(n_1, f n_2) \left (  
-\frac{11}{6} - \ln f 
 + \ep \; g_{\rm coll}(f)
 \right ),
\end{align}
where the  function $g_{\rm coll}(f)$ 
evaluates to 
\be
g_{\rm coll}(f)= 
-\frac{67}{9}
+\frac{2 \pi ^2}{3}
+ \frac{11}{6} \ln f
+ \ln^2 f.
\ee

\subsection{Remainders for two- and three-parton contributions to the soft function}
Construction of local subtraction terms described above for the $ggg$ final state can be extended to the 
other ones.  Hence, summing relevant contributions for each color factor,
\be
\Delta\tilde s^{(3)}_{X,\{a,b\}}(u)
 = \Delta\tilde s^{(3,R)}_{X,\{a,b\}}(u)
 + \Delta\tilde s^{(3,V)}_{X,\{a,b\}}(u)
 + \Delta\tilde s^{(3,\mathrm{ren})}_{X,\{a,b\}}(u) \,,
\label{eq:mes-sum}
\ee
infrared poles cancel and we obtain the following finite $\mathcal{O}(\epsilon^0)$ coefficients.

\paragraph{Gluon contribution} To present the result, we  introduce to $N$-Jettiness-dependent functions
\begin{align}
L_{\TauN,1}=\ln\frac{\TauN(n_1,fn_2)}{\TauN(n_1+fn_2)},\qquad
 L_{\TauN,2}=\ln\frac{\TauN(\tilde p_1,\tilde p_2,\tilde p_3)}
                     {\TauN(\tilde p_1+\tilde p_2+\tilde p_3)} \,,    
\end{align}
and write 
\begin{multline}
 \Delta\tilde s^{(3)}_{C_A^2,\{a,b\}}(u)
 =32\Biggl[\int[\rmd\Omega_{12}]\int_0^1\rmd f\,f\,Y_{ab}(n_1,n_2,f)\,L_{\TauN,1}
 \\
 {}+\sum_{(mn)}\int[\rmd\Omega_{123}]\int_0^1\rmd\xi\,\rmd\eta\,\xi^3\eta\,
 \bar S_\eta\bar C_{mn}\Bigl(\theta^{(mn)}w^{(3)}_{ab}(\tilde p_1,\tilde p_2,\tilde p_3)\,L_{\TauN,2}\Bigr)\Biggr],
 \label{eq:mes-finite-remainder}
\end{multline}
where we need to consider summation over
$(mn) \in  \{(12),(13),(23) \}$. The function $Y_{ab}$ reads
\begin{align}
 Y_{ab}(n_1,n_2,f) ={} & w^{(2)}_{ab}(n_1,fn_2)
 \left(\frac{11}{3}(L_\mu-\ln 2)+2\ln^2 f+\frac{1}{2}\ln^2 2-g_{\rm coll}(f)\right) \nonumber \\
 {}
 {} & +\sum_{(\alpha\beta)}a_{\alpha\beta}
 \left((2\ln f+\ln 2)\ln\rho_{\alpha\beta}
 +\frac{1}{2}\ln^2\rho_{\alpha\beta}
 +{\rm Li}_2\!\left(1-\frac{\rho_{\alpha\beta}}{2}\right)-\frac{\pi^2}{6}\right) \nonumber \\
 {} & -\frac{1}{2}W_{V,\{a,b\}}^{(2),{\rm fin}}(n_1,fn_2) \,,
\end{align}
where 
\be
L_\mu=\frac{1}{2} 
\ln\!\bigl[ (\mu\bar u)^2
\TauN(n_1,fn_2)\TauN(n_1+fn_2) 
\bigr] \,,
\ee 
and $(\alpha \beta) \in  \{(12),(1a),(1b),(2a),(2b),(ab)\}$ need to be considered.

\paragraph{Remaining contributions} Since the momenta in Eq.~\eqref{eqe8} are ordered in energy, we need to explicitly symmetrize the $gq\bar q$ integrand
by summing over all permutations $(i,j,k)$ of $(1,2,3)$. The only parton that may develop infra-red singularities is the gluon. Hence, separating terms in which the gluon is the softest particle ($i=3$), we find
\begin{multline}
 \Delta\tilde s^{(3)}_{C_F T_F n_f,\{a,b\}}(u)
 =32\Biggl[\int[\rmd\Omega_{12}]\int_0^1\rmd f\,f\,Y_{ab,F}(n_1,fn_2)\,L_{\TauN,1}
 +\int[\rmd\Omega_{123}]\int_0^1\rmd\xi\,\rmd\eta\,\xi^3\eta
 \\
 {}\times\biggl\{\sum_{\substack{(i,j,k)\\i=3}}\sum_{r\in\{j,k\}}
 \bar S_\eta\bar C_{ri}\Bigl(\tilde\theta^{(ri)}w^{(3)}_{ab,F}(\tilde p_i,\tilde p_j,\tilde p_k)\,L_{\TauN,2}\Bigr)
 \\
 {}+\sum_{\substack{(i,j,k)\\i<3}}\sum_{r\in\{j,k\}}
 \bar C_{ri}\Bigl(\tilde\theta^{(ri)}w^{(3)}_{ab,F}(\tilde p_i,\tilde p_j,\tilde p_k)\,L_{\TauN,2}\Bigr)\biggr\}\Biggr],
 \label{eq:mes-nf-cf}
\end{multline}
\begin{multline}
 \Delta\tilde s^{(3)}_{C_A T_F n_f,\{a,b\}}(u)
 =32\Biggl[\int[\rmd\Omega_{12}]\int_0^1\rmd f\,f\,Y_{ab,A}(n_1,fn_2)\,L_{\TauN,1}
 +\int[\rmd\Omega_{123}]\int_0^1\rmd\xi\,\rmd\eta\,\xi^3\eta
 \\
 {}\times\biggl\{\sum_{\substack{(i,j,k)\\i=3}}
 \bar S_\eta\bar C_{jk}\Bigl(w^{(3)}_{ab,A}(\tilde p_i,\tilde p_j,\tilde p_k)\,L_{\TauN,2}\Bigr)
 \\
 {}+\sum_{\substack{(i,j,k)\\i<3}}
 \bar C_{jk}\Bigl(w^{(3)}_{ab,A}(\tilde p_i,\tilde p_j,\tilde p_k)\,L_{\TauN,2}\Bigr)\biggr\}\Biggr],
 \label{eq:mes-nf-ca}
\end{multline}
\begin{equation}
 \Delta\tilde s^{(3)}_{(T_F n_f)^2,\{a,b\}}(u)
 =32\int[\rmd\Omega_{12}]\int_0^1\rmd f\,f\,Y_{ab,ff}(n_1,fn_2)\,L_{\TauN,1}.
\label{eq:mes-nf-ff}
\end{equation}
The functions $w^{(3)}_{ab,F}$ and $w^{(3)}_{ab,A}$ are the corresponding
dipole coefficients of the $gq\bar q$ current~\cite{Catani:2022hkb,DelDuca:2022noh}.
In Eq.~\eqref{eq:mes-nf-cf} only the $gq$ and $g\bar q$ pairs have collinear
singularities. Restricting the partition in Eq.~\eqref{eq:mes-ggg-sector-weights}
to these two pairs and normalizing their weights to sum to unity gives
\begin{align}
 \tilde\theta^{(ji)}=\frac{\theta^{(ji)}}{\theta^{(ji)}+\theta^{(ki)}}
 =\frac{\rho_{ki}}{\rho_{ji}+\rho_{ki}},\qquad
 \tilde\theta^{(ki)}=1-\tilde\theta^{(ji)}.
\end{align}
In Eq.~\eqref{eq:mes-nf-ca} only the $q\bar q$ pair has a collinear
singularity, so its sector has unit weight.

Finally, the functions $Y_{ab,F/A/ff}$ in Eqs.~(\ref{eq:mes-nf-cf},\ref{eq:mes-nf-ca},\ref{eq:mes-nf-ff}) read
\begin{align}
 Y_{ab,F}(n_1,fn_2) &= w_q(n_1,fn_2)\left[\ln^2 f+(2\ln f+3)\ln(\rho_{12}/2)
       +2\,{\rm Li}_2(1-\rho_{12}/2)+5-2\pi^2/3\right]\,,\notag\\
 Y_{ab,A}(n_1,fn_2) &= \frac{w_q(n_1,fn_2)}{2}\sum_{\alpha\beta} c_{\alpha\beta}
   \left[\frac{1}{2}\ln^2(2f^2\rho_{\alpha\beta})+{\rm Li}_2(1-\rho_{\alpha\beta}/2)\right]
   +\frac{22}{3}w_q(n_1,fn_2) L_\mu \notag\\*
 &\quad + w_g(n_1,fn_2)\left[\frac{2}{3}\ln f+\frac{4}{3}\ln2-\frac{23}{9}-\frac{4}{3} L_\mu\right] \nonumber \\
   & \quad -\frac{1}{2}\left[
   W^{(2),{\rm fin}}_{V,\{a,b\};q\bar q}(n_1,fn_2)
   +W^{(2),{\rm fin}}_{V,\{a,b\};q\bar q}(fn_2,n_1)
   +W^{(2),{\rm fin}}_{V,\{a,b\};gg}(n_1,fn_2)
   \right]\,,\notag\\
 Y_{ab,ff}(n_1,fn_2) &= w_q(n_1,fn_2)\left[-\frac{20}{9}+\frac{4}{3}\ln(2f\rho_{12})-\frac{8}{3}L_\mu\right]\,,
 \label{eq:mes-fermionic-kernels}
\end{align}
where $c_{1a}=c_{1b}=c_{2a}=c_{2b}=1$ and $c_{12}=c_{ab}=-2$. In the above equation, the functions $W^{(2),{\rm fin}}_{V,\{a,b\};q\bar q}$ and $W^{(2),{\rm fin}}_{V,\{a,b\};gg}$ denote the $C_A T_F n_f$ coefficients of the finite one-loop interferences in the convention of Section~\ref{sec5.1}.

\section{Numerical results and comparison to the literature}
\label{sec:results}

We finally combine the analytic result for the inclusive $0$-Jettiness soft function derived in Section~\ref{sec:incl} with the numerical evaluation of the correction $\Delta \tilde{s}^{(3)}$ to obtain the $0$-Jettiness soft function as
\begin{equation}
    \tilde{s}^{(R),\,(3)}_{\Tau} = \tilde{s}^{(R),\,(3)}_{\TauBar} + \Delta \tilde{s}^{(3)} \,.
\end{equation}
In order to compare to the calculation of Ref.~\cite{Baranowski:2024vxg}, we focus on the three-loop boundary term of the soft function in the Laplace space. 
We obtain the following numerical values
\begin{align}\label{eq:sinc_num_vals}
\tilde{s}^{(R),\,(3)}_{\TauBar} &= C_R\left(-942.406 \,C_A^2 + 984.513\,C_A\, T_F \, n_f+ 34.9248 \,C_F \, T_F \,n_f- 187.54 \,T_F^2\, n_f^2\right)\,,\\ 
\label{eq:deltas_num_vals_ours}
\Delta \tilde{s}_{\rm OBS}^{(3)} &= C_R\left(189.4(9)\,C_A^2 -144.80(3)\,C_A\,T_F\,n_f + 34.04(5)\,C_F \,T_F \,n_f -18.7125(9)\,T_F^2 \,n_f^2\right)\,,\\
\label{eq:deltas_num_vals_ours_FKS}
\Delta \tilde{s}_{\rm MES}^{(3)} &= C_R\left(188.9(5)\,C_A^2 -145.0(4)\,\,\,\,C_A\,T_F\,n_f + 34.01(3)\,C_F \,T_F \,n_f -18.7126(7)\,T_F^2 \,n_f^2\right)\,,
\end{align}
where $\Delta \tilde{s}_{\rm OBS}^{(3)}$ and $\Delta \tilde{s}_{\rm MES}^{(3)}$ denote the results obtained with the observable-based and matrix-element-based infrared subtractions, respectively.
To compare with previous literature, we obtain a prediction for $\Delta \tilde{s}^{(3)}$ by subtracting $\tilde{s}^{(R),\,(3)}_{\TauBar}$ from the result of Ref.~\cite{Baranowski:2024vxg}. We find
\begin{align}\label{eq:deltas_num_vals}
\Delta \tilde{s}^{(3)}_{\text{Ref.~\cite{Baranowski:2024vxg}}} &= C_R\left(188.63\,C_A^2 -144.789\,C_A\,T_F\,n_f + 34.0178\,C_F \,T_F \,n_f -18.7125\,T_F^2 \,n_f^2\right)\,,
\end{align}
showing excellent agreement of the two computations. The results quoted above were obtained in less than one hour on a normal laptop. 
The matrix-element subtraction method is considerably faster thanks to the fact that the counterterms are integrated analytically over the radiation phase space.
We observe that $\Delta\tilde{s}^{(3)}$ accounts for about $10\%$ of the total soft constant $\tilde{s}^{(R),\,(3)}_{\Tau}$.
This performance strongly suggests that extending the method to observables with an arbitrary number of hard directions is computationally efficient.

\section{Conclusions and Outlook}
\label{sec:conclusions}

In this paper, we have applied 
the semi-numerical framework introduced in Ref.~\cite{Buonocore:2026yai} as an 
efficient method for calculating $N$-Jettiness soft functions,
to the $0$-Jettiness case at three loops in QCD. 
The calculation provides a direct test of the method at the perturbative order at which the phase-space structure and the pattern of infrared singularities become significantly  involved for the first time. The result, presented in Section~\ref{sec:results}, is in excellent agreement with the previous calculation of Ref.~\cite{Baranowski:2024vxg}. Since the two calculations rely on entirely different computational strategies, this agreement also constitutes an important independent validation of the three-loop result of Ref.~\cite{Baranowski:2024vxg}.

The main result of our investigation is that, after an appropriate reorganization of the calculation, infrared singularities of the three-loop calculation reduce to a structure that is effectively analogous to that of a next-to-leading-order computation. The singular limits can therefore be treated with local subtraction terms of a relatively simple form, hence making the computation amenable to standard numerical techniques.

To demonstrate the feasibility of the method, we developed and implemented two local subtraction schemes for the numerical calculation. In the observable-based scheme, each local counterterm is proportional to the squared real-emission matrix element, which makes the cancellation of infrared singularities numerically stable. Determining the pole coefficients of the integrated counterterms requires numerical integration over the unresolved phase space, including the extra-dimensional angles. In the matrix-element-based scheme, we construct counterterms from the soft and collinear limits of the squared matrix elements so that the singularities cancel locally in phase space before integration with the measurement function. Both schemes, applied here to \(0\)-Jettiness, extend naturally to the dipole contributions to the \(N\)-Jettiness soft function for an arbitrary number of hard directions.

The simplification observed here is particularly relevant for soft functions involving more than two Wilson lines at three loops, which were out of reach with previous approaches. We foresee that their computations will become realistically attainable with the strategy presented here. For processes with four or more hard emitters, multi-point color correlators (tripole and higher) contribute starting at two loops. The extension of the method of Ref.~\cite{Buonocore:2026yai} to the treatment of such higher-point structures beyond NNLO will be addressed in future work.
An immediate next step will be the computation of the dipole contribution to the $1$-Jettiness soft function  at N$^3$LO in QCD. This constitutes a central element in the future N$^3$LO computation of the $V$+jet class of processes via $N$-Jettiness slicing~\cite{Boughezal:2015dva,Gaunt:2015pea} and also for the $3$-jet production at this perturbative order  at a lepton collider.

\section*{Acknowledgments}
KM is  partially supported by the Deutsche Forschungsgemeinschaft (DFG, German Research Foundation) under grant 396021762 - TRR 257.
The work of AP is supported by the ERC Consolidator Grant 101169614.
The work of LB, MD, PM and GV was funded by the European Union (ERC, grant agreement No.~101044599). Views and opinions expressed are, however, those of the authors only and do not necessarily reflect those of the European Union or the European Research Council Executive Agency. Neither the European Union nor the granting authority can be held responsible for them.

\section*{Note added:} While this article 
was being prepared for publication, the preprint~\cite{aglietti2026} reported another numerical determination for the ${\cal O}(\alpha_s^3)$ constant for $0$-Jettiness, in agreement with our result.

\appendix

\section{Laplace Transforms}
\label{app:transform}

Following \eqref{eqn:LT-softfunc}, we define the Laplace transform of a function $f$ as 
\begin{align}
  \tilde{f}(u)\equiv\LT[f](u)= \int_0^\infty \mathrm{d} \ell \, e^{-u \ell} f(\ell)\,,  
\end{align}
where $u$ is the Laplace conjugate to $\ell$.  For convenience we introduce
\begin{align}
  L_u &\equiv \ln(u e^{\gamma_E}\mu)\,,
\end{align}
with $\gamma_E$ being the Euler–Mascheroni constant. Acting with the Laplace transform on both sides of~\eqref{eqn:plus-dist-exp}, we find
\begin{align}
  \LT[\ell^{-1+a\epsilon}\mu^{-a\epsilon}](u)
  &= \frac{1}{\mu}\frac{\LT[\delta(\ell/\mu)](u)}{a\epsilon}
   + \frac{1}{\mu}\sum_{n=0}^\infty \frac{(a\epsilon)^n}{n!}\,
      \LT[\cL_n(\ell/\mu)](u)\,.
  \label{eq:LT-distribution}
\end{align}
The left-hand side evaluates to
\begin{align}
    \label{eqn:LT-tauaep}
  \LT[\ell^{-1+a\epsilon}\mu^{-a\epsilon}](u)
  &\equiv \mu^{-a\epsilon}\int_0^\infty \mathrm{d} \ell \, e^{-u \ell}\, \ell^{-1+a\epsilon}
   = (u\mu)^{-a\epsilon} \Gamma(a\epsilon)\,.
\end{align}
Expanding this result in $\epsilon$, we obtain the following dictionary for Laplace transforms of plus distributions
\begin{align}
\label{eq:laplace-rules}
  \frac{1}{\mu}\LT[\delta(\ell/\mu)](u)
  &= 1\,, \\
 \frac{1}{\mu} \LT[\cL_0(\ell/\mu)](u)
  &= -L_u\,, \\
 \frac{1}{\mu} \LT[\cL_1(\ell/\mu)](u)
  &= \frac{1}{2}L_u^2  + \frac{\pi^2}{12}\,, \\
 \frac{1}{\mu} \LT[\cL_2(\ell/\mu)](u)
  &= -\frac{1}{3} L_u^3 - \frac{\pi^2}{6} L_u - \frac{2}{3}\zeta_3 \,, \\
 \frac{1}{\mu} \LT[\cL_3(\ell/\mu)](u)
  &= \frac{1}{4} L_u^4 + \frac{\pi^2}{4} L_u^2  + 2 \zeta_3 L_u + \frac{3\pi^4}{80} \,.
\end{align}
Laplace transformations of higher-order plus distributions can be obtained in the same manner but are not relevant for this article.

\section{Integration over $\rho$ in triple-real phase space}
\label{app:rho-integral}

In this appendix, we present the details of the analytic integration over the variable $\rho$ for the counterterm defined on the triple-real phase space. We recall that, within a given sector $\{i,j\}$, the variable $\rho$ is directly related to the rapidity of the remaining parton $k$ (with $k\neq i,j$) through $y_k = \frac{1}{2}\ln\rho$. In the rescaled parametrization introduced in Sec.~\ref{subsec:deltaSR}, the matrix element becomes independent of $\rho$, considerably simplifying the structure of the corresponding integration. Starting from Eq.~\eqref{eq:ptkint}, we need to evaluate integrals of the form
\begin{equation}\label{eq:int-rho}
 I_a =
 \frac{1}{\epsilon} \int_{0}^{\infty} \frac{d\rho}{\rho}
 \left[
 \Tau(\hat{p}_1+\hat{p}_2+\hat{p}_3)^{a\epsilon}
 -
 \Tau(\hat{p}_i+\hat{p}_j,\hat{p}_k)^{a\epsilon}
 \right] = a\,J_1 + \epsilon\frac{a^2}{2}\,J_2+{\cal O}(\epsilon^2)\,,
\end{equation}
where the logarithmic moments $J_i$ are defined in Eq.~\eqref{eq:rho-logarithmic-moments}.
For the triple-real counterterm, $a$ is equal to six, while for the case of the virtual, the relevant values are $a=6$ for the bare contribution and $a=4$ for the coupling-renormalization counterterm, see Eq.~\eqref{eq:virt_res}.

Since the difference in square brackets starts at $\mathcal{O}(\epsilon)$, the 
integral in Eq.~(\ref{eq:int-rho}) is finite, and its expansion in $\epsilon$ must be carried out up to the first order. In the rescaled parametrization, the observables $\Tau(\hat{p}_1+\hat{p}_2+\hat{p}_3)$ and $\Tau(\hat{p}_i+\hat{p}_j,\hat{p}_k)$ take a remarkably simple form, namely
\begin{align}
\Tau(\hat{p}_1+\hat{p}_2+\hat{p}_3) &= \min \left\{ \frac{1 + \eta}{\sqrt{\rho}}, (1 + \zeta) \sqrt{\rho}\right\}, \notag \\
\Tau(\hat{p}_i+\hat{p}_j,\hat{p}_k) &= \min \left\{ \frac{1}{\sqrt{\rho}}, \sqrt{\rho}\right\} + \min \left\{ \frac{\eta}{\sqrt{\rho}}, \zeta \sqrt{\rho}\right\}\,.
\end{align}
The integration over $\rho$ can be carried out analytically to all orders in $\epsilon$. The result is conveniently expressed in terms of the incomplete Beta function,
\begin{equation}
B_{z}\!\left(a,b\right)
\equiv
\int_{0}^{z} \rmd u\,
u^{a-1}(1-u)^{b-1},
\end{equation}
and takes the form
\begin{equation}
    I_a =
    g_a(\zeta,\eta)\,\Theta(\zeta-\eta)
    +
    g_a(\eta,\zeta)\,\Theta(\eta-\zeta),
\end{equation}
where
\begin{equation}
\begin{aligned}
g_a(\zeta,\eta)
=
-\frac{1}{a\epsilon^{2}}
\Bigg[
&\,2(1+\zeta)^{a\epsilon}
\left(\frac{\eta}{\zeta}\right)^{\frac{a\epsilon}{2}}
+2(1+\eta)^{a\epsilon}
-4\bigl[(1+\zeta)(1+\eta)\bigr]^{\frac{a\epsilon}{2}}
\\
&\qquad
+a\epsilon\,(-\eta)^{\frac{a\epsilon}{2}}
\left(
B_{-\zeta}\!\left(-\frac{a\epsilon}{2},\,1+a\epsilon\right)
-
B_{-\eta}\!\left(-\frac{a\epsilon}{2},\,1+a\epsilon\right)
\right)
\Bigg].
\end{aligned}
\end{equation}
When expanded in $\epsilon$, the function $g_a(\zeta,\eta)$ can be expressed in terms of classical polylogarithms up to weight $k + 2$ for the term of order $\mathcal{O}(\epsilon^k)$. In the present case, we require their evaluation up to weight three, which is performed using the efficient numerical subroutine \textsc{Hplog}~\cite{Gehrmann:2001pz}. We note that the integration weight $I_a$ depends solely on the variables $\eta$ and $\zeta$, which are not associated with any singular limits of the matrix element. Consequently, for fixed values of $\eta$ and $\zeta$, the weight $I_a$ remains constant and does not introduce any additional complications in the sector-decomposition procedure described at the end of Sec.~\ref{subsec:deltaSR}. For completeness, we report below the explicit expressions of $g_a(\zeta,\eta)$ up to second order in the $\epsilon$ expansion, namely
\begin{align}
 g_a&(\zeta,\eta) = -\frac{a}{2} \bigg[2 \log (\zeta +1) \log \left(\frac{\eta }{\zeta  \eta +\zeta
   }\right)+\log ^2{\zeta}+\log ^2(\zeta +1)-\log ^2{\eta}\notag \\ & \hspace{5cm}+\log ^2(\eta +1)+2
   \text{Li}_2\left(-\frac{1}{\zeta }\right)-2 \text{Li}_2\left(-\frac{1}{\eta
   }\right)\bigg]
\notag \\ 
&+ \frac{a^2}{12}\epsilon \bigg[3 \log ^2(\eta +1) \log \left(\frac{\zeta +1}{\eta ^2}\right)+3 \log
   ^2(\zeta +1) \log \left(\frac{\eta +1}{\eta ^2}\right)-3 \log ^2{\zeta } (3
   \log (\zeta +1)+\log {\eta })\notag \\ & \phantom{aaaa} -3 \log (\zeta +1) \log ^2{\eta }+6 \log (\zeta
   +1) \log {\zeta } (2 \log (\zeta +1)+\log {\eta })+2 \log ^3{\zeta }-5 \log
   ^3(\zeta +1)\notag \\ & \phantom{aaaa} +\log ^3{\eta }-\log ^3(\eta +1)+6 \log ^2{\eta } \log (\eta
   +1)+6 \text{Li}_2\left(-\frac{1}{\zeta }\right) (\log {\zeta }-2 \log (\zeta
   +1)-\log {\eta })\notag \\ &\phantom{aaaa}+6 \text{Li}_3\left(-\frac{1}{\zeta }\right)+12
   \text{Li}_3\left(\frac{1}{\zeta +1}\right)-6 \text{Li}_3\left(-\frac{1}{\eta
   }\right)-12 \text{Li}_3\left(\frac{1}{\eta +1}\right)+12 \log (\eta +1)
   \text{Li}_2\left(-\frac{1}{\eta }\right)\bigg] 
\;,
\end{align}
where $\zeta_3 = 1.20206...$. 

The algebraic complexity of the $\rho$ integration grows rapidly when extending the calculation to an arbitrary number $N$ of hard legs. The main difficulty arises from resolving the multiple minima entering the definition of the $N$-Jettiness observable. We emphasize, however, that performing the $\rho$ integration independently is advantageous for the numerical evaluation of the remaining multidimensional integral, since it leads to a more localized integration domain and thereby improves numerical stability.

Motivated by these considerations, we investigate an alternative numerical strategy that, in the present case, can be validated against the analytical result derived above. This provides a direct assessment of both its accuracy and computational efficiency.
In this approach, the $\rho$ integration is performed numerically as a one-fold integral for fixed values of the remaining integration variables, i.e. after these have been sampled by the Monte Carlo integrator. Specifically, we employ a globally adaptive Gauss--Kronrod quadrature algorithm~\cite{Kronrod1965,Patterson1968}, as implemented in the \textsc{QUADPACK} library~\cite{Piessens1983Quadpack,WilliamsQuadpack}. The results are in excellent agreement with the analytical evaluation, demonstrating that this strategy provides a viable alternative when an analytic treatment of the $\rho$ integral becomes prohibitively cumbersome. This approach will be relevant for the three-loop computation of the soft function in the multi-leg case.

\section{Collinear limit of the non-iterative 
three-gluon contribution}
\label{appc}

In this appendix we discuss the general structure of the collinear limit
$p_m\parallel p_n$ entering the subtraction operator $C_{mn}$. We denote
the remaining gluon by $r$. We write the rescaled soft momenta of Eq.~\eqref{eqn:J_ab-doublecol-spin-averaged}
as $p_u=E_u(1,\vec n_u)$ for $u\in\{m,n,r\}$. We observe
that in the $(mn)$ sector, the operator $C_{mn}$ projects gluon $n$ onto the
direction of gluon $m$ at fixed $E_m$, $E_n$ and spectator momentum $p_r$. The
massless parent and the energy fraction used in the counterterm are
\[
 P_{\rm F}=(E_m+E_n)(1,\vec n_m),\qquad z_E=\frac{E_m}{E_m+E_n}.
\]
We evaluate the measurement as $\Delta T_6(P_{\rm F},p_r)$ and keep the
pole denominator $p_m\cdot p_n=E_m E_n\rho_{mn}$ at its original
phase-space value, with $\rho_{mn}=1-\vec n_m\cdot\vec n_n$.
The local spin correlation also depends on the azimuth of gluon $n$
about $\vec n_m$. To specify it, write $\bar p_m=E_m(1,-\vec n_m)$ and
decompose the original momentum as
\begin{equation}
 p_n^\mu=\frac{E_n}{2E_m}(2-\rho_{mn})p_m^\mu
        +\frac{E_n}{2E_m}\rho_{mn}\bar p_m^\mu+\ell_\perp^\mu .
        \label{eqC1}
\end{equation}
Here $\ell_\perp\cdot p_m=\ell_\perp\cdot\bar p_m=0$ and
$-\ell_\perp^2=E_n^2\rho_{mn}(2-\rho_{mn})$.
The unit vector $e_\perp^\mu=\ell_\perp^\mu/\sqrt{-\ell_\perp^2}$
specifies the transverse direction in the counterterm.

For the isolated $p_m\parallel p_n$ limit we take $\rho_{mn}\to0$ at
fixed $E_m,E_n,\vec n_m,p_r$ and transverse direction $e_\perp$.
Since $p_m=z_E P_{\rm F}$, expansion of 
Eq.~(\ref{eqC1}) in $\rho_{mn}$ gives 
\begin{equation}
 p_n^\mu=(1-z_E)P_{\rm F}^\mu
       +E_n\sqrt{2\rho_{mn}}\,e_\perp^\mu
       +\frac{E_n\rho_{mn}}{2E_m}(\bar p_m^\mu-p_m^\mu)
       +\mathcal O(E_n\rho_{mn}^{3/2}).
 \label{eq:cmn-fixed-expansion}
\end{equation}
Terms quadratic in $\ell_\perp$ in the numerator of a double pole
contribute to the single pole, since
\begin{equation}
 \frac{\ell_\perp^\mu\ell_\perp^\nu}{p_m\cdot p_n}
 =\frac{E_n}{E_m}(2-\rho_{mn})\,e_\perp^\mu e_\perp^\nu
 \;\xrightarrow{\rho_{mn}\to0}\;
 2\,\frac{1-z_E}{z_E}\,e_\perp^\mu e_\perp^\nu .
 \label{eq:cmn-transverse-product}
\end{equation}

Consider now an $a,b$ dipole with hard light-like momenta  $p_a,p_b$. To obtain
$C_{mn}w_{ab}^{(3)}$, we multiply the current by $p_m\cdot p_n$, take
$\rho_{mn}\to0$ at fixed azimuth, and divide the residue by
$E_mE_n\rho_{mn}$ at the original phase-space point. For $\ell=a,b$,
we write $A_\ell=P_{\rm F}\cdot p_\ell$ and $B_\ell=p_r\cdot p_\ell$.
With $s=P_{\rm F}\cdot p_r$ and $h=p_a\cdot p_b$, the three-gluon
eikonal of Ref.~\cite{Catani:2019nqv} gives
\begin{equation}
 \label{eq:RRRc12}
 \begin{aligned}
 (p_m\cdot p_n)\,C_{mn}w_{ab}^{(3)}
 &=T_0+P_{\mu\nu}\Big[
      p_a^\mu p_a^\nu T_{p_a p_a}+p_b^\mu p_b^\nu T_{p_b p_b}
      +p_r^\mu p_r^\nu T_{p_r p_r}\\
 &\phantom{{}=T_0+P_{\mu\nu}\Big[}{}
      +p_a^\mu p_b^\nu T_{p_a p_b}+p_a^\mu p_r^\nu T_{p_a p_r}
      +p_b^\mu p_r^\nu T_{p_b p_r}\Big],\\
 T_0&=4(1-\ep)\frac{(1-z_E+z_E^2)^2}{z_E(1-z_E)}
       \left[\frac{A_a B_b-A_b B_a}{s(A_a+B_a)(A_b+B_b)}\right]^2 .
 \end{aligned}
\end{equation}
The spin-dependent splitting tensor in these variables is
\begin{equation}
 \label{eq:PggRRR}
 P_{\mu\nu}
 =-g_{\mu\nu}\left(\frac{z_E}{1-z_E}+\frac{1-z_E}{z_E}\right)
   +2(1-\ep)z_E(1-z_E)\,e_{\perp,\mu}e_{\perp,\nu}.
\end{equation}
With $H=A_a B_b+A_b B_a-sh$ and $K=2/[s(A_a+B_a)(A_b+B_b)]$, the
tensor coefficients read
\begin{align}
 T_{p_r p_r} &= K\,\frac{2h}{s}, &
 T_{p_a p_r} &= K\,\frac{h(A_a B_b-A_b B_a-2B_a B_b)}{A_a B_a B_b},
 \notag\\
 T_{p_a p_a} &= K\,\frac{A_b H-sh B_b}{A_a B_a B_b}, &
 T_{p_a p_b} &= K\,\frac{sh(A_a B_b+A_b B_a+2B_a B_b)-2A_a A_b H}
                         {A_a A_b B_a B_b}.
\end{align}
The coefficients $T_{p_b p_r}$ and $T_{p_b p_b}$ follow by
interchanging $a$ and $b$. In this limit the sector weight
$\theta^{(mn)}$ tends to unity. Multiplying
$C_{mn}w_{ab}^{(3)}$ by $\Delta T_6(P_{\rm F},p_r)$ therefore gives
the local counterterm $C_{mn}\,\theta^{(mn)}J_{ab}$ with its azimuthal
dependence intact.

For the integrated counterterm we first average over the azimuth of
gluon $n$ about $\vec n_m$ at fixed $\rho_{mn}$. The parent $P_{\rm F}$
and the spectator $p_r$ are fixed in this average, so the projected
measurement is independent of the azimuth. If
$d_{\mu\nu}(P_{\rm F})$ denotes the polarization sum transverse to
$P_{\rm F}$ and $\bar p_m$, then
$\langle e_{\perp,\mu}e_{\perp,\nu}\rangle_\phi
=d_{\mu\nu}(P_{\rm F})/(d-2)$, with $d-2=2(1-\ep)$. The
spin-averaged splitting function reads
\begin{equation}
 \label{eq:PggRRRave}
 P(z_E)=\frac{d^{\mu\nu}(P_{\rm F})P_{\mu\nu}}{d-2}
       =\frac{z_E}{1-z_E}+\frac{1-z_E}{z_E}+z_E(1-z_E).
\end{equation}
The symmetric part of the tensor multiplying $P_{\mu\nu}$ in
Eq.~\eqref{eq:RRRc12} is transverse to $P_{\rm F}$, so we can take
its trace with $-g_{\mu\nu}$. Using the coefficients above gives
\begin{equation}
 \label{eq:RRRc12ave}
 T_0-P(z_E)\left[hT_{p_a p_b}+B_a T_{p_a p_r}+B_b T_{p_b p_r}\right]
 =2P(z_E)\,w_{ab}^{(2)}(P_{\rm F},p_r),
\end{equation}
where $w_{ab}^{(2)}$ is the non-iterative two-gluon eikonal function of
Ref.~\cite{Catani:2019nqv}. Restoring the pole denominator and the
projected measurement yields Eq.~\eqref{eqn:J_ab-doublecol-spin-averaged},
\[
 \big\langle C_{mn}\,\theta^{(mn)}J_{ab}\big\rangle_\phi
 =\frac{2P(z_E)}{E_m E_n\rho_{mn}}\,w_{ab}^{(2)}(P_{\rm F},p_r)
   \,\Delta T_6(P_{\rm F},p_r).
\]
The remaining angular integral over $1/\rho_{mn}$ is given in Eq.~\eqref{eqe25}.

\bibliographystyle{JHEP}
\bibliography{rref}

\end{document}